\documentclass[11pt]{article}

\usepackage[margin=2cm]{geometry} 

\usepackage[utf8]{inputenc}

\usepackage{enumitem}

\usepackage{cite}

\usepackage[color=yellow]{todonotes}

\usepackage{amsmath,amssymb,amsthm,bm}

\usepackage{graphicx}
\usepackage{tikz-3dplot}
\usetikzlibrary{decorations.pathreplacing}
\usetikzlibrary{decorations.pathmorphing}
\usetikzlibrary{patterns}
\usetikzlibrary{calc}
 \usepackage{amsfonts}
 \usepackage{mathtools}
\usepackage[colorlinks=true, allcolors=blue]{hyperref}
\usepackage[subrefformat=parens]{subcaption}
\usepackage{float}
\usepackage[most]{tcolorbox}

\DeclareMathOperator{\OS}{S}

\theoremstyle{plain}
\newtheorem{thm}{Theorem}[section]

\newtheorem{prop}[thm]{Proposition}

\theoremstyle{definition}
\newtheorem{defn}{Definition}[section]
\newtheorem{exm}[defn]{Example}
\newtheorem{rem}[defn]{Remark}

\numberwithin{equation}{section}

\title{Conditional symmetries of quad-graph partial difference equations with an application to the lpKdV equation
}
\author{Yuki Kinoshita$^1$\thanks{Email: nokinokinyr15@keio.jp} ~and Linyu Peng$^2$\thanks{Corresponding author. Email: l.peng@mech.keio.ac.jp}
\vspace{0.4cm}
\\
{\it 1. Graduate School of Science and Technology, Keio University,} 
{\it Yokohama 223-8522, Japan}\\
{\it 2. Department of Mechanical Engineering, Keio University,} 
{\it Yokohama 223-8522, Japan}\\
}

\begin{document}

\maketitle

\begin{abstract}
Conditional symmetries generalize classical symmetry methods and provide a means of constructing reductions of nonlinear equations that may not be obtainable through classical symmetries. However, their systematic formulation for fully discrete equations remains relatively underdeveloped. In this paper, we address this issue for quad-graph equations, which are partial difference equations relating the values of a dependent variable at the four vertices of an elementary quadrilateral.
We develop a framework for conditional symmetries of quad-graph equations based on an invariant surface condition (ISC) and the requirement that the linearized symmetry condition (LSC) hold on the solution space of the augmented system consisting of the original equation and the ISC. We show that, under suitable assumptions, the conditional LSC is equivalent to a consistency condition requiring two recursive constructions to yield the same value of the dependent variable at a given lattice point. This equivalence is established for generalized conditional symmetries whose characteristics depend on the values of the dependent variable at $2k+1$ lattice points, where $k$ is an arbitrary positive integer.
%
As an application, we derive several families of conditional symmetries for the lattice potential Korteweg--de Vries equation and investigate the corresponding symmetry reductions. 
These include twisted reductions of a type studied previously. Furthermore, certain reductions yield a hierarchy of integrable discrete maps, for which we construct Lax pairs. We also obtain explicit solutions for some of the reduced systems and show that, for $k=3$, a particular reduction leads to the McMillan map.
%
\end{abstract}

\vspace{0.2cm}

\noindent\textbf{Keywords:}
conditional symmetries,
quad-graph equations,
lattice potential Korteweg--de Vries equation

\section{Introduction}
\label{sec:introduction}


Lie symmetry methods provide a systematic and powerful framework for the analysis of differential equations, enabling reductions in the number of independent variables or the order of the equations, the construction of group-invariant solutions, and various other applications
\cite{Olver1993,BCA2010}.
In classical symmetry analysis, an infinitesimal generator, represented by a vector field, defines a symmetry of a differential equation if its prolongation to the jet space satisfies the infinitesimal invariance criterion, also known as the linearized symmetry condition (LSC), on the solution space of the equation. Various generalizations of classical symmetry methods have been developed. Among these, conditional symmetry methods relax the classical invariance requirement by introducing an additional invariant surface condition (ISC) and requiring the LSC to hold only on the solution space of the augmented system comprising the original differential equation and the ISC. Thus, the symmetry condition is required to hold not on the solution space of the original equation alone, but on the more restricted solution space defined by the augmented system.

The idea of conditional symmetries can be traced back to the study of symmetries of the heat equation by Bluman and Cole \cite{BlumanCole1969}. By incorporating the ISC into the symmetry analysis, their approach yields reductions that cannot, in general, be obtained from classical Lie symmetries. Closely related formulations of conditional invariance were developed in a series of works by Fushchych and his collaborators, including the early works published under the name Fushchich \cite{Fushchych1991,FushchychZhdanov1992}. Olver and Rosenau generalized this idea by incorporating additional conditions into the symmetry analysis and studying the resulting overdetermined systems \cite{OlverRosenau1986,OlverRosenau1987}. 
Around the same time, Clarkson and Kruskal introduced a direct method for obtaining reductions without explicitly invoking group-theoretic arguments \cite{ClarksonKruskal1989}. Later, Levi and Winternitz showed that all the new reductions of the Boussinesq equation found in \cite{ClarksonKruskal1989} can also be obtained by the conditional symmetry method \cite{LeviWinternitz1989}. The general relationship between the two approaches was subsequently clarified by Olver \cite{Olver1994}, who showed that, under appropriate assumptions on the infinitesimals, they are equivalent. In particular, the direct method can be interpreted within the framework of conditional symmetries when the infinitesimals associated with the independent variables are independent of the dependent variables.

The systematic computation of conditional symmetries was further advanced by Clarkson and Mansfield using differential Gr\"{o}bner bases \cite{ClarksonMansfield1994Algorithms}, with applications to nonlinear heat equations \cite{ClarksonMansfield1994Heat} and to the Boussinesq equation \cite{Clarkson1995}.
It was also shown that symmetry reductions can be obtained not only from Lie point conditional symmetries, but also from generalized, also known as higher-order, conditional symmetries, whose characteristics may depend on derivatives of the dependent variables. Such generalized conditional symmetries have been studied in \cite{Zhdanov1995,LiuFokas1996,FokasLiu1994,FokasLiu1994TMF}, leading to reductions and the construction of a variety of physically relevant solutions. Further discussions of conditional symmetries of differential equations can be found in \cite{OlverVorobev1996,KunzingerPopovych2009}.

Considerable effort has been devoted to extending symmetry methods for differential equations to differential-difference (or semi-discrete) equations and fully discrete equations; see, for example, \cite{LeviWinternitz2006,Hydon2014,Peng2017,PengHydon2022,Dorodnitsyn2010}. In particular, conditional symmetries for differential-difference equations were introduced in \cite{LeviWinternitz1993} and extended to 
generalized conditional symmetry reductions in \cite{ChouQu2001}. Levi, Rodr\'{i}guez, and Thomova investigated symmetry-preserving discretizations of the Boussinesq equation and reductions of the resulting discrete schemes with respect to conditional symmetries \cite{LeviRodriguezThomova2020}. For fully discrete equations, however, the theory of conditional symmetries has not been developed to the same extent. 

Among fully discrete equations, partial difference equations involving the values of a dependent variable at the four vertices of an elementary quadrilateral are commonly referred to as quad-graph equations. These equations have attracted considerable attention in the study of discrete integrable systems. In particular, using consistency around a cube as an integrability criterion, Adler, Bobenko, and Suris classified integrable quad-graph equations under the assumptions of affine linearity, $D_4$ symmetry, and the tetrahedron property \cite{AdlerBobenkoSuris2003}. This classification is now known as the Adler--Bobenko--Suris (ABS) classification.
The symmetry properties of quad-graph equations have also been extensively investigated. Lie point and generalized symmetries were studied in \cite{TongasTsoubelisPapageorgiou2005,RasinHydon2007,TongasTsoubelisXenitidis2007}, while generalized symmetries have also been shown to provide effective criteria for integrability \cite{LeviYamilov2009,LeviYamilov2011}. Despite these developments, a systematic theory of conditional symmetries for quad-graph equations has yet to be established.

In this paper, we develop a framework for conditional symmetries of quad-graph equations and study the reductions arising from them. We formulate the LSC on finite lattice stencils, considering characteristics that depend on the values of the dependent variable at $2k+1$ lattice points, where $k$ is an arbitrary positive integer. Our main result establishes a connection between the conditional LSC and a consistency condition for recursive constructions of solutions. More precisely, for three-point (i.e., $k=1$) conditional symmetries, we prove that, under suitable local assumptions, the conditional LSC is equivalent to the requirement that two distinct recursive constructions yield an identical value of the dependent variable at a common lattice point. We then extend this equivalence to conditional symmetries involving $2k+1$ lattice points for arbitrary positive integers $k$.

As an application, we study the lattice potential Korteweg--de Vries (lpKdV) equation, which corresponds to the H1 equation in the ABS classification. By adopting suitable ans\"atze for the characteristics, we derive several three-point conditional symmetries and infinite families of $(2k+1)$-point conditional symmetries. Some of the corresponding symmetry reductions are of the twisted type studied in \cite{OrmerodVanDerKampHietarintaQuispel2014}. Another family of conditional symmetries gives rise to a hierarchy of integrable discrete maps. The map for $k=2$ is 
solvable, whereas for $k\geq 3$, we construct a Lax pair for each map by reducing the Lax representation of the lpKdV equation. 
In the special case $k=3$, the resulting map reduces to the McMillan map.

The paper is organized as follows. In Section \ref{sec:quad_graph_conditional_symmetries}, we develop the general framework for conditional symmetries of quad-graph equations and establish the equivalence between the conditional LSC and the associated consistency condition. In Section \ref{sec:lpkdv_conditional_symmetries}, we apply this framework to the lpKdV equation, deriving three-point and infinitely many $(2k+1)$-point conditional symmetries. We then investigate the resulting reductions and construct Lax pairs for certain reduced systems, with details of the derivations given in Appendix \ref{app:lax_derivation}.
Finally, we summarize our results and discuss possible directions for future research.

\section{Conditional symmetries of quad-graph equations}
\label{sec:quad_graph_conditional_symmetries}

In this section, we briefly review classical symmetries of quad-graph equations and define conditional symmetries by requiring the LSC to hold on solutions that also satisfy an additional ISC. We then establish the equivalence between the conditional LSC and a consistency condition for recursive constructions, first for three-point and subsequently for general $(2k+1)$-point conditional symmetries. This result provides the basis for the analysis of the lpKdV equation in Section \ref{sec:lpkdv_conditional_symmetries}.

A quad-graph is a lattice (or graph) whose elementary faces are quadrilaterals.
Each face is bounded by four edges connecting four vertices.
Let the discrete independent variables $(m,n)\in\mathbb Z^2$ be coordinates of the two-dimensional lattice and a dependent variable $u(m,n)$ be assigned to each lattice point. For simplicity of notation, we write
\begin{equation}
\label{eq:lattice_variable_notation}
 u_{i,j}=u(m+i,n+j),\quad i,j\in\mathbb{Z}.
\end{equation}
The forward shift operators in the $m$- and $n$-directions are denoted by $\OS_m$ and $\OS_n$, respectively. They can be extended to act on functions as well. 
For instance, their actions on a function $f(m,n,u_{0,0})$ are given by
\begin{equation}
\label{eq:shift_operators}
 \OS_m\!f(m,n,u_{0,0})=f(m+1,n,u_{1,0}),\quad
 \OS_n\!f(m,n,u_{0,0})=f(m,n+1,u_{0,1}).
\end{equation}

A quad-graph equation is a difference equation involving the values of the dependent variable at the four vertices of an elementary quadrilateral, which we write as
\begin{equation}
\label{eq}
F(m,n,u_{0,0},u_{1,0},u_{0,1},u_{1,1})=0.
\end{equation}
A quad-graph equation may also depend on lattice parameters associated with the respective lattice directions, as is common for integrable systems. For simplicity, we assume that the equation \eqref{eq} depends explicitly on the dependent variable at all four vertices; that is,
\begin{equation}
    \frac{\partial F}{\partial u_{0,0}},\quad   \frac{\partial F}{\partial u_{1,0}},\quad   \frac{\partial F}{\partial u_{0,1}},\quad   \frac{\partial F}{\partial u_{1,1}} 
\end{equation}
are all nonzero. In particular, equation \eqref{eq} can be locally solved for $u_{1,1}$ and is therefore equivalent to
\begin{equation}
\label{eq:quad_graph_solved_for_u11}
 u_{1,1}=K(m,n,u_{0,0},u_{1,0},u_{0,1}),
\end{equation}
for some function $K$ by the implicit function theorem.



\subsection{Classical symmetries}
\label{sec:quad_graph_classical_symmetries}

Following \cite{RasinHydon2007}, consider a one-parameter transformation 
\begin{equation}
    (m,n,u_{0,0}) \mapsto (m,n, {u}'_{0,0})  \text{ with } {u}'_{0,0}=u_{0,0}+\varepsilon Q +O(\varepsilon^2), 
\end{equation} 
and its prolongations 
\begin{equation}
    u'_{i,j}=u_{i,j}+\varepsilon \OS_m^i\!\OS_n^j \!Q + O(\varepsilon ^2).
\end{equation}
It is a symmetry of \eqref{eq} if it maps every solution of \eqref{eq} to a solution of the same equation. 
That is, if
\begin{equation}
    F(m,n,u'_{0,0},u'_{1,0},u'_{0,1},u'_{1,1})=0
\end{equation}
whenever \eqref{eq} holds. Alternatively, this can be interpreted as the LSC: 
\begin{equation}
\label{eq:general_quad_graph_LSC}
 \textbf{pr}\,\mathbf{v}(F)
 =0 \text{ whenever \eqref{eq} holds,} 
\end{equation}
where $\mathbf{v}=Q\frac{\partial}{\partial u_{0,0}}$ is the corresponding infinitesimal generator with $Q$ the characteristic of $\mathbf{v}$, whose prolongation is
\begin{equation}
\label{eq:prolonged_vector_field}
 \textbf{pr}\,\mathbf{v}
 =\sum_{i,j\in\mathbb Z}\left(\OS_m^i\!\OS_n^j\!Q\right)
   \frac{\partial}{\partial u_{i,j}}.
\end{equation}
The invariance $\textbf{pr}\,\mathbf{v}(F)=0$ (on solutions of \eqref{eq}) can be expanded as
\begin{equation}\label{eq:SQ}
     \frac{\partial F}{\partial u_{0,0}}Q
 +\frac{\partial F}{\partial u_{1,0}}\OS_m\!Q
 +\frac{\partial F}{\partial u_{0,1}}\OS_n\!Q
 +\frac{\partial F}{\partial u_{1,1}}\OS_m\!\OS_n\!Q=0
\end{equation}
on solutions.

The symmetry is called a Lie point symmetry if the characteristic $Q$ is of the form 
\begin{equation}
    Q=Q(m,n,u_{0,0}).
\end{equation}
For difference equations, we are often more interested in 
generalized symmetries,
whose characteristics are of the form
\begin{equation}\label{eq:highQ}
    Q=Q(m,n,[u]),
\end{equation}
where $[u]$ denotes $u_{0,0}$ and finitely many of its shifts. See \cite{RasinHydon2007,Hydon2014,Xenitidis2018b} for examples of symmetries of quad-graph equations as well as difference equations of other types.

\subsection{Conditional symmetries}
\label{sec:conditional_lsc_and_compatibility}


Motivated by the conditional symmetry approach for differential equations, we now define conditional symmetries of the quad-graph equation \eqref{eq}.

\begin{defn}[Conditional symmetry]
\label{def:conditional_symmetry}
A vector field 
\begin{equation}
    \mathbf{v}=Q(m,n,[u])\frac{\partial}{\partial u_{0,0}}
\end{equation}
is a conditional symmetry of the quad-graph equation \eqref{eq} if it satisfies the conditional LSC 
\begin{equation}
\label{eq:general_conditional_LSC}
 \textbf{pr}\,\mathbf{v}(F)=0 \text{ whenever } \mathcal{A} \text{ holds},
\end{equation}
where the system $\mathcal{A}$ is defined by the quad-graph equation and the ISC as follows
\begin{equation}
\label{eq:conditional_system}
 \mathcal{A}=\left\{F(m,n,u_{0,0},u_{1,0},u_{0,1},u_{1,1})=0,~ Q(m,n,[u])=0\right\}.
\end{equation}
\end{defn}

In this paper, we consider conditional symmetries whose characteristics are of the form
\begin{equation}
\label{eq:two_k_plus_one_characteristic}
 Q=Q(m,n,u_{0,0},u_{1,0},\ldots,u_{k,0},
                 u_{0,1},\ldots,u_{0,k}), \quad k=1,2,\ldots,
\end{equation}
subject to
\begin{equation}
\label{eq:nondegeneracy_condition_for_higher_order_Q}
    \frac{\partial Q}{\partial u_{k,0}}\neq 0, \quad \frac{\partial Q}{\partial u_{0,k}}\neq 0.
\end{equation}
We call them $(2k+1)$-point conditional symmetries.
Before introducing the general theory, let us consider an example.

\begin{exm}
\label{exm:illustrative_conditional_not_classical}
We show that the vector field 
\begin{equation}
    \mathbf{v} = Q\frac{\partial }{\partial u_{0,0}}, \quad Q(u_{1,0},u_{0,1})=u_{1,0}-u_{0,1}-C
\end{equation}
is a conditional symmetry (but not a classical symmetry) of the quad-graph equation
\begin{equation}
\label{eq:illustrative_quad_equation}
 F=u_{1,1}-u_{0,0}+(u_{1,0}-u_{0,1})^2=0,
\end{equation}
where $C$ is an arbitrary constant. 

First, we have
\begin{equation}
\label{eq:illustrative_LSC}
\begin{aligned}
 \textbf{pr}\,\mathbf{v}(F)
&=-Q+2(u_{1,0}-u_{0,1})\OS_m\!Q
 -2(u_{1,0}-u_{0,1})\OS_n\!Q+\OS_m\!\OS_n\!Q
\\
&=-(u_{1,0}-u_{0,1}-C)+2(u_{1,0}-u_{0,1})(u_{2,0}-u_{1,1}-C)
\\
&\quad-2(u_{1,0}-u_{0,1})(u_{1,1}-u_{0,2}-C)
+u_{2,1}-u_{1,2}-C.
\end{aligned}
\end{equation}
\begin{itemize}
 \item Using \eqref{eq:illustrative_quad_equation} repeatedly to eliminate $u_{1,1}$, $u_{2,1}$ and $u_{1,2}$, we rewrite \eqref{eq:illustrative_LSC} as
 \begin{equation}\label{eq:clasym}
 \begin{aligned}
      \textbf{pr}\,\mathbf{v}(F) &= 2u_{0,0} \left(u_{2,0}-u_{0,2}-2(u_{1,0}-u_{0,1})\right) + 2(u_{1,0}-u_{0,1}) (u_{2,0}+u_{0,2})\\
      &\quad +4(u_{1,0}-u_{0,1})^3-2(u_{2,0}-u_{0,2})(u_{1,0}-u_{0,1})^2 -u_{2,0}^2+u_{0,2}^2.
       \end{aligned}
 \end{equation}
 Obviously, this does not vanish for all $u_{0,0},u_{1,0},u_{2,0},u_{0,1},u_{0,2}$. Hence, it is not a classical symmetry.
 \item However, by further taking the ISC $Q=0$ into account, 
 all the values in \eqref{eq:clasym} can be expressed in terms of $u_{0,0}$ and $u_{1,0}$, and \eqref{eq:clasym} vanishes identically:
 \begin{equation}
     \textbf{pr}\,\mathbf{v}(F)=0.
 \end{equation}
Hence, $\mathbf{v}$ is a conditional symmetry of the quad-graph equation.
In more detail, the $u_{2,0}$ and $u_{0,2}$ in \eqref{eq:clasym} are given by shifted ISCs, i.e.,
\begin{equation}\label{eq:exmSQ}
    u_{2,0}-u_{1,1}-C=0,\quad u_{1,1}-u_{0,2}-C=0,
\end{equation}
with $u_{1,1}$ 
given by
\eqref{eq:illustrative_quad_equation}.
\end{itemize}

This conditional symmetry can be used to reduce the quad-graph equation and hence obtain an exact solution. Substituting the ISC $Q=0$ into the quad-graph equation \eqref{eq:illustrative_quad_equation}, we obtain a linear difference equation
\begin{equation}
\label{eq:illustrative_diagonal_reduction}
 u_{1,1}-u_{0,0}+C^2=0.
\end{equation}
By using the shifted ISCs \eqref{eq:exmSQ}, 
this gives the following linear ordinary difference equations (O$\Delta$Es)
\begin{equation} \label{eq:illustrative_n_reduction}
 u_{2,0}-u_{0,0}=C-C^2,\quad 
 u_{0,2}-u_{0,0}=-C-C^2.
\end{equation}
Solving them and substituting the resulting solution back into the quad-graph equation, 
we obtain the following exact solutions of \eqref{eq:illustrative_quad_equation}:
\begin{equation}
\label{eq:illustrative_exact_solution}
 u(m,n)
 =\frac{C-C^2}{2}m
 -\frac{C+C^2}{2}n
 +c_1+c_2(-1)^{m+n},
\end{equation}
where $c_1,c_2$ are arbitrary constants. 
\end{exm}


\subsection{
Calculation of conditional symmetries through the conditional LSC
}
\label{sec:three_point_compatibility}

\begin{figure}[htbp]
    \centering
    \begin{tikzpicture}[scale=1.5]
        \tikzset{
            gridline/.style={dashed, thick},
            outer/.style={circle, draw=black, minimum size=5.5mm, inner sep=0pt},
            simple/.style={circle, draw=black, fill=gray!40, minimum size=3.5mm, inner sep=0pt}
        }
        \def\drawcross#1#2{
            \draw[thick] (#1-0.15,#2-0.15) -- (#1+0.15,#2+0.15);
            \draw[thick] (#1-0.15,#2+0.15) -- (#1+0.15,#2-0.15);
        }

        \begin{scope}[shift={(0,0)}]
            \node at (0.5,1.4) {\large (E1)};
            \draw[gridline] (0,0) rectangle (1,1);
            \node[outer] at (0,0) {}; \node[simple] at (0,0) {};
            \node at (0,0) [below left=1.2mm] {$u_{i,j}$};
            \node[outer] at (1,0) {}; \node[simple] at (1,0) {};
            \node at (1,0) [below right=1.2mm] {$u_{i+1,j}$};
            \node[outer] at (0,1) {}; \node[simple] at (0,1) {};
            \node at (0,1) [above left=1.2mm] {$u_{i,j+1}$};
            \node[simple] at (1,1) {}; \drawcross{1}{1}
            \node at (1,1) [above right=1.2mm] {$u_{i+1,j+1}$};
        \end{scope}

        \begin{scope}[shift={(3.5,0)}]
            \node at (0.5,1.4) {\large (E2)};
            \draw[gridline] (0,0) rectangle (1,1);
            \node[outer] at (0,0) {}; \node[simple] at (0,0) {};
            \node at (0,0) [below left=1.2mm] {$u_{i,j}$};
            \node[outer] at (1,0) {}; \node[simple] at (1,0) {};
            \node at (1,0) [below right=1.2mm] {$u_{i+1,j}$};
            \node[simple] at (0,1) {}; \drawcross{0}{1}
            \node at (0,1) [above left=1.2mm] {$u_{i,j+1}$};
        \end{scope}

        \begin{scope}[shift={(7,0)}]
            \node at (0.5,1.4) {\large (E3)};
            \draw[gridline] (0,0) rectangle (1,1);
            \node[outer] at (0,0) {}; \node[simple] at (0,0) {};
            \node at (0,0) [below left=1.2mm] {$u_{i,j}$};
            \node[simple] at (1,0) {}; \drawcross{1}{0}
            \node at (1,0) [below right=1.2mm] {$u_{i+1,j}$};
            \node[outer] at (0,1) {}; \node[simple] at (0,1) {};
            \node at (0,1) [above left=1.2mm] {$u_{i,j+1}$};
        \end{scope}

    \end{tikzpicture}
    \caption{
    At each quad-graph, 
    the value marked by a cross is calculated from the values marked by double circles
    using the system $\mathcal{A}$ given by \eqref{eq:three-point_augmented_system}. For (E1), the quad-graph equation $F=0$ is used, while for (E2) and (E3), the ISC $Q=0$ is applied.}
    \label{fig:elimination_rules}
\end{figure}
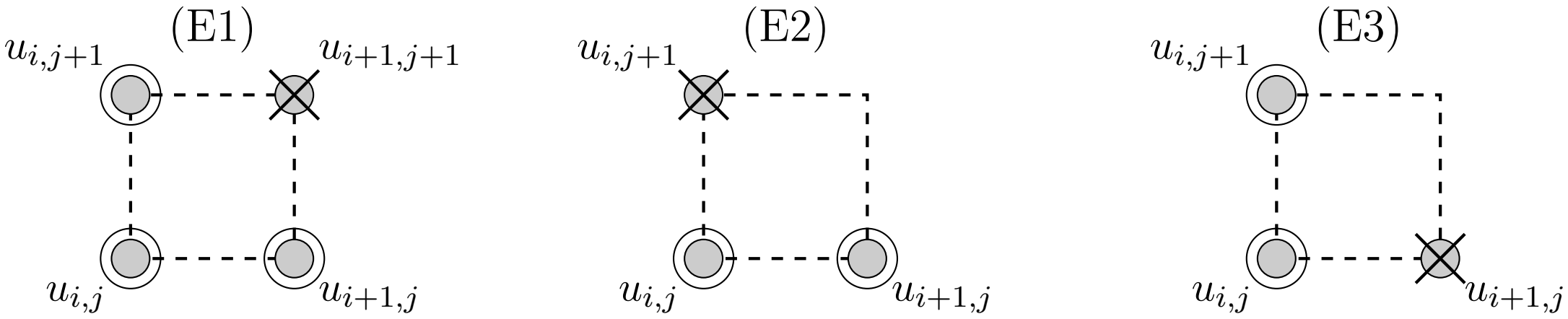

Conditional symmetries are determined by the conditional LSC \eqref{eq:general_conditional_LSC}. In this subsection, we show how such symmetries can be obtained in practice by starting with three-point symmetries 
%
with $k=1$ in \eqref{eq:two_k_plus_one_characteristic}, whose characteristics take the form
\begin{equation}
\label{eq:three_point_characteristic}
 Q=Q(m,n,u_{0,0},u_{1,0},u_{0,1}), \text{ subject to } \frac{\partial Q}{\partial u_{1,0}}\neq 0, \quad \frac{\partial Q}{\partial u_{0,1}}\neq 0.
\end{equation}
Now the conditional LSC \eqref{eq:general_conditional_LSC} becomes
\begin{equation}
\label{eq:three-point_LSC}
\begin{aligned}
     & \quad \frac{\partial F}{\partial u_{0,0}}Q(m,n,u_{0,0},u_{1,0},u_{0,1})
 +\frac{\partial F}{\partial u_{1,0}}\OS_m\!Q(m,n,u_{0,0},u_{1,0},u_{0,1})
 \\
 &+\frac{\partial F}{\partial u_{0,1}}\OS_n\!Q(m,n,u_{0,0},u_{1,0},u_{0,1})
 +\frac{\partial F}{\partial u_{1,1}}\OS_m\!\OS_n\!Q(m,n,u_{0,0},u_{1,0},u_{0,1})=0 \text{ whenever } \mathcal{A} \text{ holds},
\end{aligned}
\end{equation}
where the system $\mathcal A$ is given by
\begin{equation}
\label{eq:three-point_augmented_system}
\mathcal{A}=\left\{F(m,n,u_{0,0},u_{1,0},u_{0,1},u_{1,1})=0,~
Q(m,n,u_{0,0},u_{1,0},u_{0,1})=0\right\}.
\end{equation}
The conditional LSC \eqref{eq:three-point_LSC} involves the following values on the lattice:
\begin{equation}
\label{eq:three_point_stencil}
\{
 u_{0,0},u_{1,0},u_{0,1},u_{1,1},
 u_{2,0},u_{0,2},u_{2,1},u_{1,2}
 \}.
\end{equation}
These values can be determined recursively from the  system \eqref{eq:three-point_augmented_system}, starting from the initial values $u_{0,0},u_{1,0}$ (or, alternatively, $u_{0,0},u_{0,1}$).  Fig. \ref{fig:elimination_rules} illustrates all necessary recursive relations to express the conditional LSC \eqref{eq:three-point_LSC} in terms of the initial values $u_{0,0},u_{1,0}$.

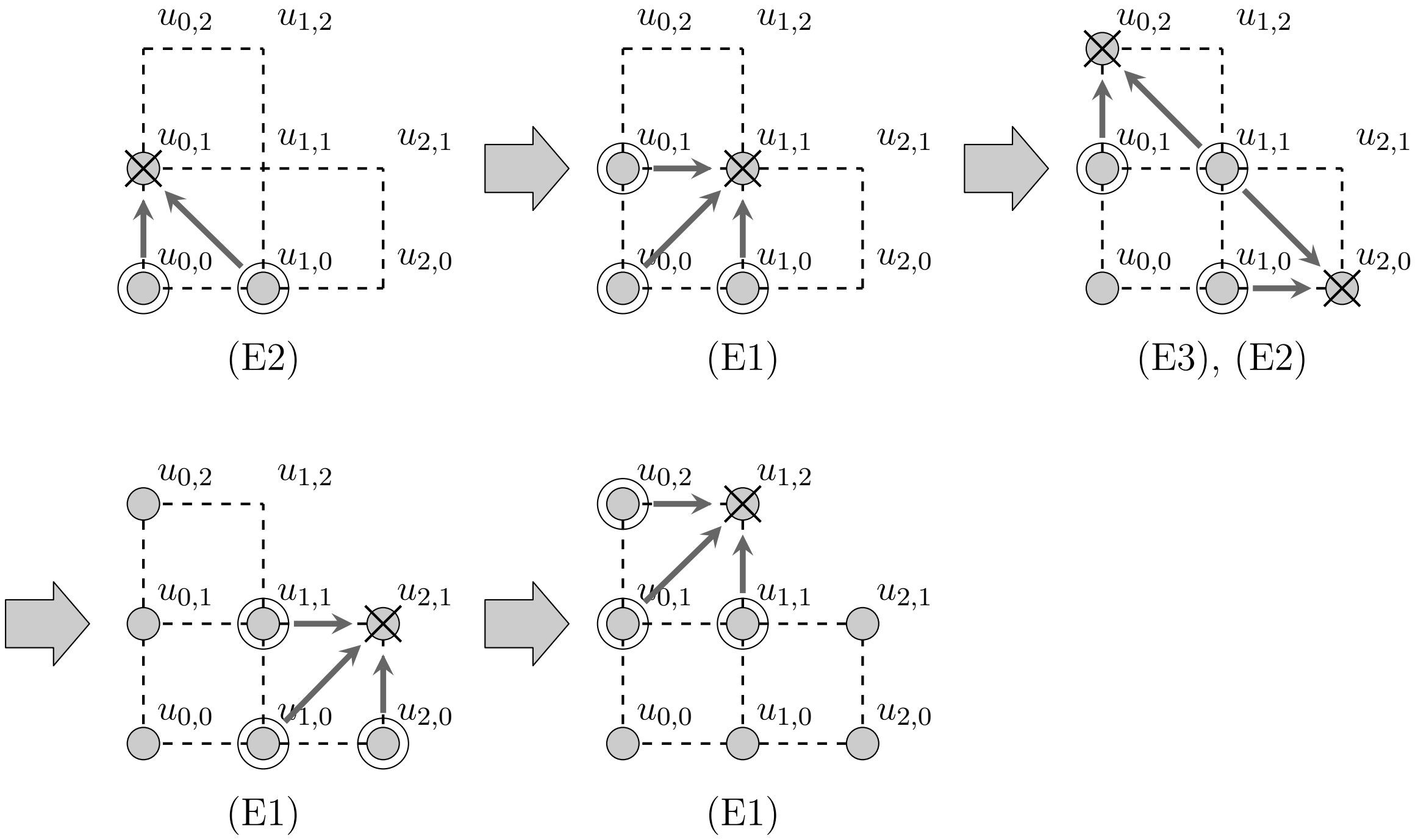
\begin{figure}[htbp]
    \centering
    \begin{tikzpicture}[scale=1.3]
        \tikzset{
            gridline/.style={dashed, thick},
            outer/.style={circle, draw=black, minimum size=5.5mm, inner sep=0pt},
            simple/.style={circle, draw=black, fill=gray!40, minimum size=3.5mm, inner sep=0pt},
            flowarrow/.style={-stealth, line width=1.8pt, black!60,
                shorten >= 1.5mm, shorten <= 1.5mm}
        }

        \def\drawstencilgrid{
            \draw[gridline] (0,0) -- (2,0);
            \draw[gridline] (0,1) -- (2,1);
            \draw[gridline] (0,2) -- (1,2);
            \draw[gridline] (0,0) -- (0,2);
            \draw[gridline] (1,0) -- (1,2);
            \draw[gridline] (2,0) -- (2,1);
            \node at (0,0) [above right=1.5mm, inner sep=1pt] {$u_{0,0}$};
            \node at (1,0) [above right=1.5mm, inner sep=1pt] {$u_{1,0}$};
            \node at (2,0) [above right=1.5mm, inner sep=1pt] {$u_{2,0}$};
            \node at (0,1) [above right=1.5mm, inner sep=1pt] {$u_{0,1}$};
            \node at (1,1) [above right=1.5mm, inner sep=1pt] {$u_{1,1}$};
            \node at (2,1) [above right=1.5mm, inner sep=1pt] {$u_{2,1}$};
            \node at (0,2) [above right=1.5mm, inner sep=1pt] {$u_{0,2}$};
            \node at (1,2) [above right=1.5mm, inner sep=1pt] {$u_{1,2}$};
        }

        \def\blockarrow#1#2{
            \begin{scope}[shift={(#1,#2)}]
                \draw[fill=gray!40, draw=black, line join=round]
                (-0.3,-0.2) -- (0.1,-0.2) -- (0.1,-0.35) --
                (0.4,0) -- (0.1,0.35) -- (0.1,0.2) -- (-0.3,0.2) -- cycle;
            \end{scope}
        }

        \def\drawcross#1#2{
            \draw[thick] (#1-0.15,#2-0.15) -- (#1+0.15,#2+0.15);
            \draw[thick] (#1-0.15,#2+0.15) -- (#1+0.15,#2-0.15);
        }

        \begin{scope}[shift={(0,0)}]
            \drawstencilgrid
            \node[outer] at (0,0) {}; \node[simple] (n00) at (0,0) {};
            \node[outer] at (1,0) {}; \node[simple] (n10) at (1,0) {};
            \node[simple] (n01) at (0,1) {}; \drawcross{0}{1}
            \draw[flowarrow] (n00) -- (n01);
            \draw[flowarrow] (n10) -- (n01);
            \node at (1,-0.6) {\large (E2)};
        \end{scope}

        \blockarrow{3.15}{1}

        \begin{scope}[shift={(4.0,0)}]
            \drawstencilgrid
            \node[outer] at (0,0) {}; \node[simple] (n00) at (0,0) {};
            \node[outer] at (1,0) {}; \node[simple] (n10) at (1,0) {};
            \node[outer] at (0,1) {}; \node[simple] (n01) at (0,1) {};
            \node[simple] (n11) at (1,1) {}; \drawcross{1}{1}
            \draw[flowarrow] (n00) -- (n11);
            \draw[flowarrow] (n10) -- (n11);
            \draw[flowarrow] (n01) -- (n11);
            \node at (1,-0.6) {\large (E1)};
        \end{scope}

        \blockarrow{7.15}{1}

        \begin{scope}[shift={(8.0,0)}]
            \drawstencilgrid
            \node[simple] (n00) at (0,0) {};
            \node[outer] at (1,0) {}; \node[simple] (n10) at (1,0) {};
            \node[outer] at (0,1) {}; \node[simple] (n01) at (0,1) {};
            \node[outer] at (1,1) {}; \node[simple] (n11) at (1,1) {};
            \node[simple] (n20) at (2,0) {}; \drawcross{2}{0}
            \node[simple] (n02) at (0,2) {}; \drawcross{0}{2}
            \draw[flowarrow] (n10) -- (n20);
            \draw[flowarrow] (n11) -- (n20);
            \draw[flowarrow] (n01) -- (n02);
            \draw[flowarrow] (n11) -- (n02);
            \node at (1,-0.6) {\large (E3), (E2)};
        \end{scope}

        \blockarrow{-0.85}{-2.8}

        \begin{scope}[shift={(0,-3.8)}]
            \drawstencilgrid
            \node[simple] (n00) at (0,0) {};
            \node[outer] at (1,0) {}; \node[simple] (n10) at (1,0) {};
            \node[simple] (n01) at (0,1) {};
            \node[outer] at (1,1) {}; \node[simple] (n11) at (1,1) {};
            \node[outer] at (2,0) {}; \node[simple] (n20) at (2,0) {};
            \node[simple] (n21) at (2,1) {}; \drawcross{2}{1}
            \node[simple] (n02) at (0,2) {};
            \draw[flowarrow] (n10) -- (n21);
            \draw[flowarrow] (n20) -- (n21);
            \draw[flowarrow] (n11) -- (n21);
            \node at (1,-0.6) {\large (E1)};
        \end{scope}

        \blockarrow{3.15}{-2.8}

        \begin{scope}[shift={(4.0,-3.8)}]
            \drawstencilgrid
            \node[simple] (n00) at (0,0) {};
            \node[simple] (n10) at (1,0) {};
            \node[outer] at (0,1) {}; \node[simple] (n01) at (0,1) {};
            \node[outer] at (1,1) {}; \node[simple] (n11) at (1,1) {};
            \node[simple] (n20) at (2,0) {};
            \node[simple] (n21) at (2,1) {};
            \node[outer] at (0,2) {}; \node[simple] (n02) at (0,2) {};
            \node[simple] (n12) at (1,2) {}; \drawcross{1}{2}
            \draw[flowarrow] (n01) -- (n12);
            \draw[flowarrow] (n11) -- (n12);
            \draw[flowarrow] (n02) -- (n12);
            \node at (1,-0.6) {\large (E1)};
        \end{scope}
    \end{tikzpicture}
    \caption{The first route for calculating all the necessary lattice values from the initial values $u_{0,0},u_{1,0}$, with $u_{1,2}$ denoted by $\widetilde u_{1,2}(u_{0,0},u_{1,0})$. 
    The system $\mathcal{A}$ is applied in the following recursive order: $Q=0$, $F=0$, $\OS_m\!Q=0$, $\OS_n\!Q=0$, $\OS_m\!F=0$, $\OS_n\!F=0$.
    }
    \label{fig:F_elimination_route}
\end{figure}

\begin{figure}[htbp]
    \centering
    \begin{tikzpicture}[scale=1.3]
        \tikzset{
            gridline/.style={dashed, thick},
            outer/.style={circle, draw=black, minimum size=5.5mm, inner sep=0pt},
            simple/.style={circle, draw=black, fill=gray!40, minimum size=3.5mm, inner sep=0pt},
            flowarrow/.style={-stealth, line width=1.8pt, black!60,
                shorten >= 1.5mm, shorten <= 1.5mm}
        }

        \def\drawstencilgrid{
            \draw[gridline] (0,0) -- (2,0);
            \draw[gridline] (0,1) -- (2,1);
            \draw[gridline] (0,2) -- (1,2);
            \draw[gridline] (0,0) -- (0,2);
            \draw[gridline] (1,0) -- (1,2);
            \draw[gridline] (2,0) -- (2,1);
            \node at (0,0) [above right=1.5mm, inner sep=1pt] {$u_{0,0}$};
            \node at (1,0) [above right=1.5mm, inner sep=1pt] {$u_{1,0}$};
            \node at (2,0) [above right=1.5mm, inner sep=1pt] {$u_{2,0}$};
            \node at (0,1) [above right=1.5mm, inner sep=1pt] {$u_{0,1}$};
            \node at (1,1) [above right=1.5mm, inner sep=1pt] {$u_{1,1}$};
            \node at (2,1) [above right=1.5mm, inner sep=1pt] {$u_{2,1}$};
            \node at (0,2) [above right=1.5mm, inner sep=1pt] {$u_{0,2}$};
            \node at (1,2) [above right=1.5mm, inner sep=1pt] {$u_{1,2}$};
        }

        \def\blockarrow#1#2{
            \begin{scope}[shift={(#1,#2)}]
                \draw[fill=gray!40, draw=black, line join=round]
                (-0.3,-0.2) -- (0.1,-0.2) -- (0.1,-0.35) --
                (0.4,0) -- (0.1,0.35) -- (0.1,0.2) -- (-0.3,0.2) -- cycle;
            \end{scope}
        }

        \def\drawcross#1#2{
            \draw[thick] (#1-0.15,#2-0.15) -- (#1+0.15,#2+0.15);
            \draw[thick] (#1-0.15,#2+0.15) -- (#1+0.15,#2-0.15);
        }

        \begin{scope}[shift={(0,0)}]
            \drawstencilgrid
            \node[outer] at (0,0) {}; \node[simple] (n00) at (0,0) {};
            \node[outer] at (1,0) {}; \node[simple] (n10) at (1,0) {};
            \node[simple] (n01) at (0,1) {}; \drawcross{0}{1}
            \draw[flowarrow] (n00) -- (n01);
            \draw[flowarrow] (n10) -- (n01);
            \node at (1,-0.6) {\large (E2)};
        \end{scope}

        \blockarrow{3.15}{1}

        \begin{scope}[shift={(4.0,0)}]
            \drawstencilgrid
            \node[outer] at (0,0) {}; \node[simple] (n00) at (0,0) {};
            \node[outer] at (1,0) {}; \node[simple] (n10) at (1,0) {};
            \node[outer] at (0,1) {}; \node[simple] (n01) at (0,1) {};
            \node[simple] (n11) at (1,1) {}; \drawcross{1}{1}
            \draw[flowarrow] (n00) -- (n11);
            \draw[flowarrow] (n10) -- (n11);
            \draw[flowarrow] (n01) -- (n11);
            \node at (1,-0.6) {\large (E1)};
        \end{scope}

        \blockarrow{7.15}{1}

        \begin{scope}[shift={(8.0,0)}]
            \drawstencilgrid
            \node[simple] (n00) at (0,0) {};
            \node[outer] at (1,0) {}; \node[simple] (n10) at (1,0) {};
            \node[outer] at (0,1) {}; \node[simple] (n01) at (0,1) {};
            \node[outer] at (1,1) {}; \node[simple] (n11) at (1,1) {};
            \node[simple] (n20) at (2,0) {}; \drawcross{2}{0}
            \node[simple] (n02) at (0,2) {}; \drawcross{0}{2}
            \draw[flowarrow] (n10) -- (n20);
            \draw[flowarrow] (n11) -- (n20);
            \draw[flowarrow] (n01) -- (n02);
            \draw[flowarrow] (n11) -- (n02);
            \node at (1,-0.6) {\large (E3), (E2)};
        \end{scope}

        \blockarrow{-0.85}{-2.8}

        \begin{scope}[shift={(0,-3.8)}]
            \drawstencilgrid
            \node[simple] (n00) at (0,0) {};
            \node[outer] at (1,0) {}; \node[simple] (n10) at (1,0) {};
            \node[simple] (n01) at (0,1) {};
            \node[outer] at (1,1) {}; \node[simple] (n11) at (1,1) {};
            \node[outer] at (2,0) {}; \node[simple] (n20) at (2,0) {};
            \node[simple] (n21) at (2,1) {}; \drawcross{2}{1}
            \node[simple] (n02) at (0,2) {};
            \draw[flowarrow] (n10) -- (n21);
            \draw[flowarrow] (n20) -- (n21);
            \draw[flowarrow] (n11) -- (n21);
            \node at (1,-0.6) {\large (E1)};
        \end{scope}

        \blockarrow{3.15}{-2.8}

        \begin{scope}[shift={(4.0,-3.8)}]
            \drawstencilgrid
            \node[simple] (n00) at (0,0) {};
            \node[simple] (n10) at (1,0) {};
            \node[simple] (n01) at (0,1) {};
            \node[outer] at (1,1) {}; \node[simple] (n11) at (1,1) {};
            \node[simple] (n20) at (2,0) {};
            \node[outer] at (2,1) {}; \node[simple] (n21) at (2,1) {};
            \node[simple] (n02) at (0,2) {};
            \node[simple] (n12) at (1,2) {}; \drawcross{1}{2}
            \draw[flowarrow] (n11) -- (n12);
            \draw[flowarrow] (n21) -- (n12);
            \node at (1,-0.6) {\large (E2)};
        \end{scope}
    \end{tikzpicture}
    \caption{An alternative route for calculating all the necessary lattice values from the initial values $u_{0,0},u_{1,0}$, with $u_{1,2}$ denoted by $\widehat u_{1,2}(u_{0,0},u_{1,0})$.  The system $\mathcal{A}$ is applied according to the following recursive order: $Q=0$, $F=0$, $\OS_m\!Q=0$, $\OS_n\!Q=0$, $\OS_m\!F=0$, $\OS_m\!\OS_n\!Q=0$. This differs from the recursion in Fig.~\ref{fig:F_elimination_route} only in the final step. 
   }
    \label{fig:Q_elimination_route}
\end{figure}
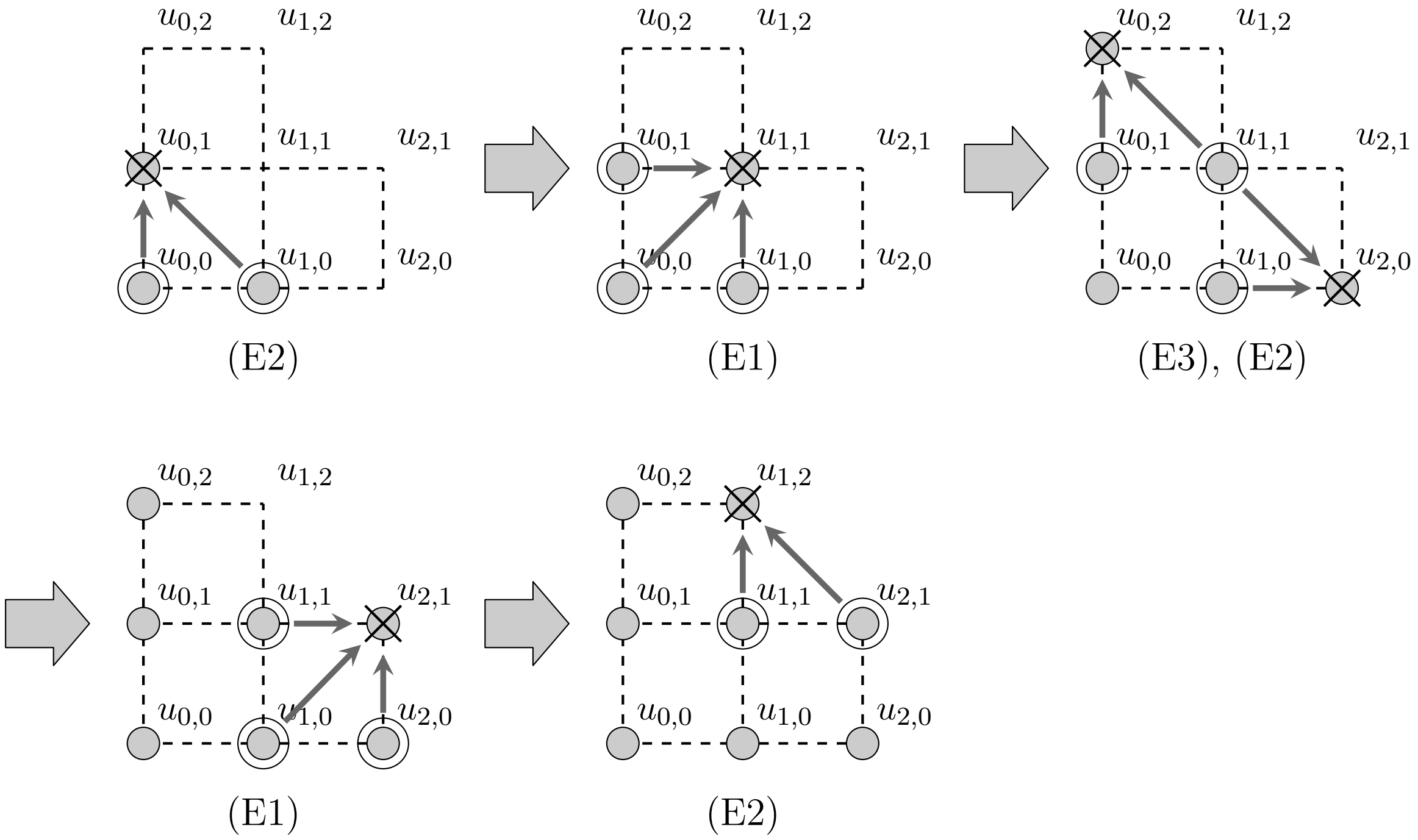

Recall that, for conditional symmetries of a partial differential equation, the continuous counterpart of the system $\mathcal{A}$ yields an ordinary differential equation as the ``consistency'' between the partial differential equation and the ISC; see \cite{BlumanCole1969,Clarkson1995,Olver1994} for details. A similar phenomenon occurs here for quad-graph equations. 
To calculate all the necessary values listed in \eqref{eq:three_point_stencil},
we can follow either of the two routes shown in
Figs.~\ref{fig:F_elimination_route} and~\ref{fig:Q_elimination_route}.
They differ only in how the upper-right corner $u_{1,2}$ (or, alternatively, $u_{2,1}$) is calculated.
These two values are denoted by $\widetilde{u}_{1,2}(u_{0,0},u_{1,0})$ and $\widehat{u}_{1,2}(u_{0,0},u_{1,0})$, respectively, and they must coincide for arbitrary initial values $u_{0,0},u_{1,0}$. That is, the system $\mathcal{A}$, given by \eqref{eq:three-point_augmented_system}, implies the necessity of ``consistency'':
\begin{equation}\label{eq:con}
   \widetilde{u}_{1,2}(u_{0,0},u_{1,0})=\widehat{u}_{1,2}(u_{0,0},u_{1,0}),\text{ for all }u_{0,0}, u_{1,0}.
\end{equation}
All other values in \eqref{eq:three_point_stencil} can be determined uniquely. As a consequence, the conditional LSC \eqref{eq:three-point_LSC} holds identically on $\mathcal{A}$ whenever the consistency condition \eqref{eq:con} is satisfied.

In practice, however, the consistency condition \eqref{eq:con} can be difficult to use directly. In the following, we provide an equivalent but more practical method for calculating conditional symmetries. Let us consider the conditional LSC \eqref{eq:three-point_LSC} along the two routes separately, before imposing the consistency condition \eqref{eq:con}. 
\begin{itemize}
\item Following the recursive route in Fig. \ref{fig:F_elimination_route}, the conditional  LSC \eqref{eq:three-point_LSC} becomes 
\begin{equation}\label{eq:qt}
    Q\left(m+1,n+1,u_{1,1}(u_{0,0},u_{1,0}),u_{2,1}(u_{0,0},u_{1,0}),\widetilde u_{1,2}(u_{0,0},u_{1,0})\right)=0, \text{ for all } u_{0,0},u_{1,0}.
\end{equation}
\item Following the recursive route in Fig. \ref{fig:Q_elimination_route}, the conditional  LSC \eqref{eq:three-point_LSC} reduces to the identity
\begin{equation}\label{eq:qh}
    Q\left(m+1,n+1,u_{1,1}(u_{0,0},u_{1,0}),u_{2,1}(u_{0,0},u_{1,0}),\widehat u_{1,2}(u_{0,0},u_{1,0})\right)\equiv 0, \text{ for all } u_{0,0},u_{1,0}.
\end{equation}
\end{itemize}
The identity \eqref{eq:qh} is the discrete counterpart of the fact that, for partial differential equations, the conditional LSC holds trivially once all differential consequences of the ISC are imposed \cite{OlverRosenau1987,KunzingerPopovych2009}.

As $\frac{\partial Q}{\partial u_{1,0}}\neq 0,\frac{\partial Q}{\partial u_{0,1}}\neq 0$ for $Q=Q(m,n,u_{0,0},u_{1,0},u_{0,1})$, the relations \eqref{eq:qt} and \eqref{eq:qh} together amount to the consistency condition \eqref{eq:con}. Since \eqref{eq:qh} holds identically, \eqref{eq:qt} alone is sufficient to determine all conditional symmetries.

To summarize, we have the following result.
\begin{prop}
\label{prop:2.1.}
Let $Q$ be of the form \eqref{eq:three_point_characteristic}.
The following conditions are equivalent and can be used to determine all three-point conditional symmetries:
\begin{equation}
\label{eq:three_point_LSC_compatibility_equivalence}
 \begin{aligned}
 &\text{the conditional LSC \eqref{eq:three-point_LSC}}
 \\
  \quad\Longleftrightarrow\quad
& \text{the consistency condition \eqref{eq:con}}\\
 \quad\Longleftrightarrow\quad
& \text{the condition \eqref{eq:qt} obtained along the recursive route in Fig. \ref{fig:F_elimination_route}}.
 \end{aligned}
\end{equation}
\end{prop}

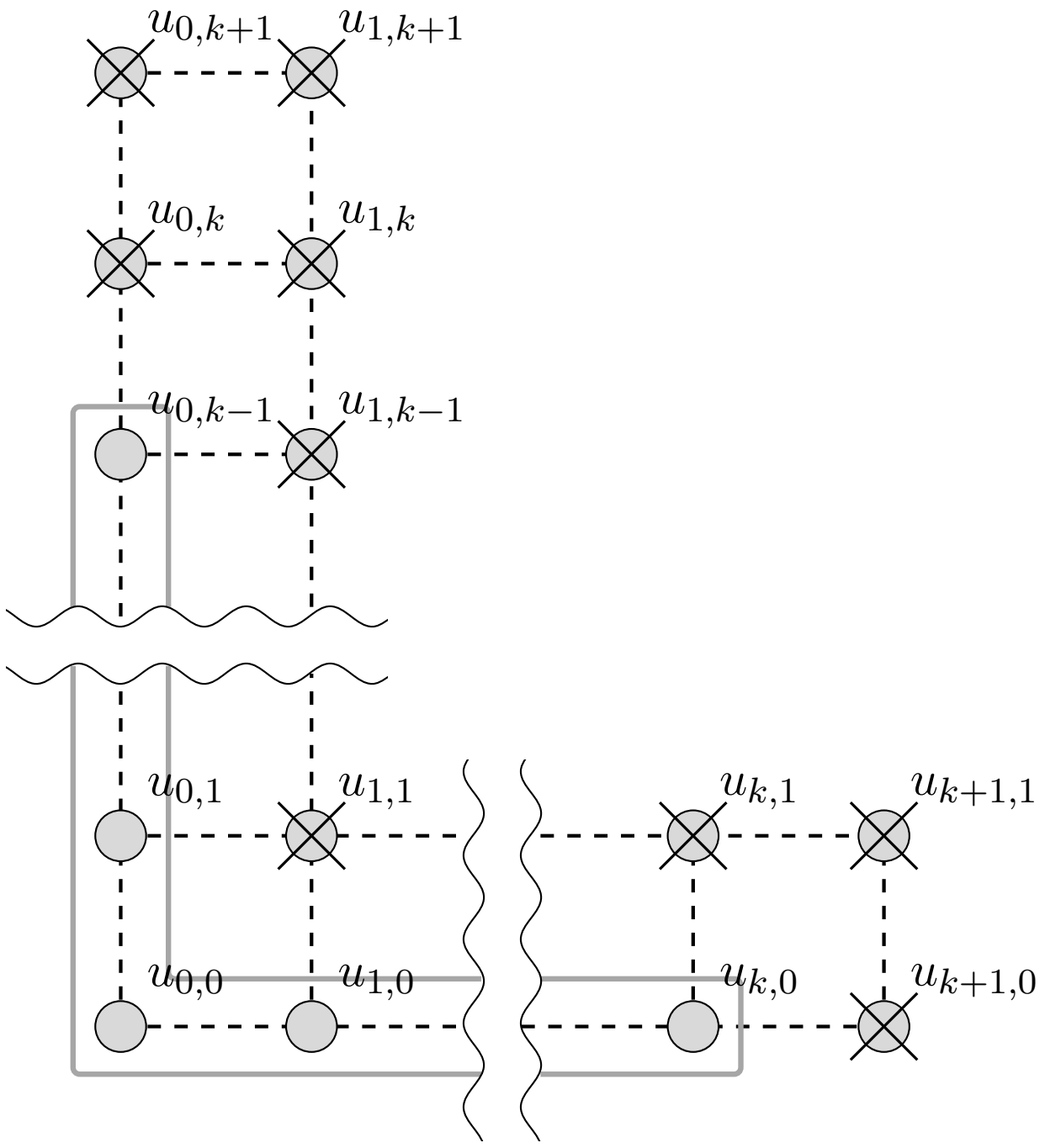
\begin{figure}[htbp]
    \centering
    \begin{tikzpicture}[scale=1.5]
        \tikzset{
            gridline/.style={dashed, thick},
            simple/.style={circle, draw=black, fill=gray!30, minimum size=4mm, inner sep=0pt},
            unknown/.style={circle, draw=black, fill=gray!30, minimum size=4mm, inner sep=0pt},
            wave/.style={decorate, decoration={snake, amplitude=0.8mm, segment length=6.6mm, pre length=0pt, post length=0pt}}
        }
        \def\drawcross#1#2{
            \draw[semithick] (#1-0.175,#2-0.175) -- (#1+0.175,#2+0.175);
            \draw[semithick] (#1-0.175,#2+0.175) -- (#1+0.175,#2-0.175);
        }

        \draw[gridline] (0,0) -- (1.8,0); \draw[gridline] (2.1,0) -- (4,0);
        \draw[gridline] (0,1) -- (1.82,1); \draw[gridline] (2.2,1) -- (4,1);
        \draw[gridline] (0,3) -- (1,3);
        \draw[gridline] (0,4) -- (1,4);
        \draw[gridline] (0,5) -- (1,5);

        \draw[gridline] (0,0) -- (0,1.8); \draw[gridline] (0,2.15) -- (0,5);
        \draw[gridline] (1,0) -- (1,1.85); \draw[gridline] (1,2.2) -- (1,5);
        \draw[gridline] (3,0) -- (3,1);
        \draw[gridline] (4,0) -- (4,1);

        \draw[very thick, gray!70, rounded corners=1.5pt]
            (-0.25, 2.2) -- (-0.25, 3.25) -- (0.25, 3.25) -- (0.25, 2.2);
        \draw[very thick, gray!70, rounded corners=1.5pt]
            (-0.25, 1.89) -- (-0.25, -0.25) -- (1.89, -0.25);
        \draw[very thick, gray!70, rounded corners=1.5pt]
            (0.25, 1.89) -- (0.25, 0.25) -- (1.89, 0.25);
        \draw[very thick, gray!70, rounded corners=1.5pt]
            (2.2, -0.25) -- (3.25, -0.25) -- (3.25, 0.25) -- (2.2, 0.25);

        \begin{scope}
            \clip (-0.6, 1.7) rectangle (1.4, 2.3);
            \draw[wave] (-0.8, 1.85) -- (1.6, 1.85);
            \draw[wave] (-0.8, 2.15) -- (1.6, 2.15);
        \end{scope}
        \begin{scope}
            \clip (1.7, -0.6) rectangle (2.3, 1.4);
            \draw[wave] (1.85, -1.0) -- (1.85, 1.6);
            \draw[wave] (2.15, -1.0) -- (2.15, 1.6);
        \end{scope}

        \node[simple] at (0,0) {}; \node at (0,0) [above right=1mm] {$u_{0,0}$};
        \node[simple] at (1,0) {}; \node at (1,0) [above right=1mm] {$u_{1,0}$};
        \node[simple] at (3,0) {}; \node at (3,0) [above right=1mm] {$u_{k,0}$};
        \node[unknown] at (4,0) {}; \drawcross{4}{0} \node at (4,0) [above right=1mm] {$u_{k+1,0}$};

        \node[simple] at (0,1) {}; \node at (0,1) [above right=1mm] {$u_{0,1}$};
        \node[unknown] at (1,1) {}; \drawcross{1}{1} \node at (1,1) [above right=1mm] {$u_{1,1}$};
        \node[unknown] at (3,1) {}; \drawcross{3}{1} \node at (3,1) [above right=1mm] {$u_{k,1}$};
        \node[unknown] at (4,1) {}; \drawcross{4}{1} \node at (4,1) [above right=1mm] {$u_{k+1,1}$};

        \node[simple] at (0,3) {}; \node at (0,3) [above right=1mm] {$u_{0,k-1}$};
        \node[unknown] at (1,3) {}; \drawcross{1}{3} \node at (1,3) [above right=1mm] {$u_{1,k-1}$};

        \node[unknown] at (0,4) {}; \drawcross{0}{4} \node at (0,4) [above right=1mm] {$u_{0,k}$};
        \node[unknown] at (1,4) {}; \drawcross{1}{4} \node at (1,4) [above right=1mm] {$u_{1,k}$};

        \node[unknown] at (0,5) {}; \drawcross{0}{5} \node at (0,5) [above right=1mm] {$u_{0,k+1}$};
        \node[unknown] at (1,5) {}; \drawcross{1}{5} \node at (1,5) [above right=1mm] {$u_{1,k+1}$};
    \end{tikzpicture}
    \caption{The stencil for $(2k+1)$-point conditional symmetries. 
    The double wavy lines indicate omitted intermediate rows and columns of the lattice. The crosses indicate the points calculated from the initial values at the unmarked points using the system \eqref{eq:conditional_system}.}
    \label{fig:general_initial_structure}
\end{figure}

 The above analysis can be immediately generalized to general $(2k+1)$-point conditional symmetries of the form \eqref{eq:two_k_plus_one_characteristic} for any $k\geq2$. Now, as shown in Fig. \ref{fig:general_initial_structure}, the conditional LSC \eqref{eq:general_conditional_LSC} depends on the following values on the lattice, i.e., all points illustrated in the figure,
\begin{equation}
\{
 u_{0,0},u_{1,0},u_{0,1},u_{1,1},
 u_{2,0},u_{0,2},u_{3,0},u_{2,1},u_{1,2},u_{0,3},\ldots,u_{k+1,0}, u_{k,1},u_{1,k},u_{0,k+1},u_{k+1,1},u_{1,k+1}\},
\end{equation}
and the initial values, which are the values at the unmarked points,
are chosen as follows:
\begin{equation}\label{eq:ivk}
     \{u_{0,0},u_{1,0},u_{0,1},\ldots,u_{k-1,0},u_{0,k-1},u_{k,0}\}.
%
\end{equation}
Similarly, two recursive routes are available for calculating $u_{1,k+1}$ (or alternatively, $u_{k+1,1}$). 
We denote by $\widetilde{u}_{1,k+1}$ the one obtained using $\OS_n^k\!F=0$ and by $\widehat u_{1,k+1}$ the one obtained using $\OS_m\!\OS_n\!Q=0$.  All other values can be uniquely determined using the system \eqref{eq:conditional_system}. 

Hence, an analogous argument with the three-point case gives the following result.
\begin{prop}
\label{prop:general_equivalence}
    Let $Q$ be of the form \eqref{eq:two_k_plus_one_characteristic} satisfying \eqref{eq:nondegeneracy_condition_for_higher_order_Q}.
    For determining the $(2k+1)$-point conditional symmetries \eqref{eq:two_k_plus_one_characteristic}, the following conditions are equivalent:
\begin{equation}
\label{eq:lpKdV_cond_LSC_equiv}
 \begin{aligned}
 &\text{the conditional LSC \eqref{eq:general_conditional_LSC}}
 \\
  \quad\Longleftrightarrow\quad
& \text{the consistency condition } \widetilde{u}_{1,k+1} = \widehat{u}_{1,k+1} \text{ for all initial values \eqref{eq:ivk}} \\
 \quad\Longleftrightarrow\quad
& Q\left(m+1,n+1,u_{1,1},u_{2,1},\ldots,u_{k+1,1},u_{1,2},\ldots,u_{1,k},\widetilde u_{1,k+1}\right)=0 \text{ for all initial values \eqref{eq:ivk}}.
 \end{aligned}
\end{equation}

\end{prop}

In the next section, we apply this method to study conditional symmetries of the lpKdV equation.
In particular, the third equivalent condition in Prop. \ref{prop:general_equivalence} (or Prop. \ref{prop:2.1.}) is convenient in practice, and we obtain several families of $(2k+1)$-point conditional symmetries and study the corresponding reductions.

\section{Conditional symmetries of the lpKdV equation}
\label{sec:lpkdv_conditional_symmetries}

In this section, we apply the framework established in the previous section to the lpKdV equation 
\begin{equation}
\label{eq:lpkdv_equation}
 (u_{1,1}-u_{0,0})(u_{1,0}-u_{0,1})=1.
\end{equation}
An equivalent form of this equation appeared in Hirota's work on nonlinear difference equations \cite{Hirota1977}.
Its integrable structure and reductions were studied by Nijhoff and Capel \cite{NijhoffCapel1995}, who also described how the potential KdV equation can be obtained through suitable continuum limits.
It also appears as the H1 equation in the ABS classification \cite{AdlerBobenkoSuris2003}. 

Since \eqref{eq:lpkdv_equation} implies $u_{1,0}-u_{0,1}\neq0$, the lpKdV equation can be written equivalently as
\begin{equation}
\label{eq:lpkdv_solved_form}
 F=u_{1,1}-K=0,
 \quad
 K=u_{0,0}+\frac{1}{u_{1,0}-u_{0,1}}.
\end{equation}



\subsection{Classical symmetries}
\label{sec:lpkdv_classical_symmetries}

Continuous symmetries of difference equations have been studied extensively; see, for example, \cite{LeviWinternitz2006,Hydon2014}.
For quad-graph equations, Rasin and Hydon \cite{RasinHydon2007} obtained classical generalized symmetries of the integrable equations in the ABS classification, including master symmetries for generating infinitely many symmetries. 
Lie point and generalized symmetries of quad-graph equations were also investigated by Tongas {\it et al.} \cite{TongasTsoubelisXenitidis2007}.

Here, we briefly recall some known Lie point and generalized symmetries of the lpKdV equation. 
The LSC
\eqref{eq:general_quad_graph_LSC} reads
\begin{equation}
\label{eq:lpkdv_LSC}
0= \textbf{pr}\,\mathbf v(F)
 =\OS_m\!\OS_n\!Q-Q
  +\frac{\OS_m\!Q-\OS_n\!Q}{(u_{1,0}-u_{0,1})^2}
\end{equation}
on solutions of the lpKdV equation.

For Lie point symmetries $Q=Q(m,n,u_{0,0})$, we eliminate $u_{1,1}$ using \eqref{eq:lpkdv_solved_form} from \eqref{eq:lpkdv_LSC} and require the resulting expression to vanish identically in 
$u_{0,0},u_{1,0},u_{0,1}$.
This yields the following three linearly independent Lie point symmetries, which span the corresponding Lie algebra:
\begin{equation}
\label{eq:lpkdv_point_characteristics}
 Q_1=1,
 \quad
 Q_2=(-1)^{m+n},
 \quad
 Q_3=(-1)^{m+n}u_{0,0}.
\end{equation}
If the characteristics are allowed to depend on shifted values, the lpKdV equation admits
generalized symmetries with the following characteristics \cite{TongasTsoubelisXenitidis2007,Hydon2014}:
\begin{equation}
\label{eq:lpkdv_generalized_characteristics}
 Q_4=\frac{1}{u_{1,0}-u_{-1,0}},
 \quad
 Q_5=\frac{1}{u_{0,1}-u_{0,-1}},
 \quad
 Q_6=\frac{m}{u_{1,0}-u_{-1,0}}
     +\frac{n}{u_{0,1}-u_{0,-1}}.
\end{equation}

The last symmetry $Q_6$ is a master symmetry of $Q_4$ and $Q_5$ \cite{TongasTsoubelisPapageorgiou2005,RasinHydon2007}.
To describe this property, let
\begin{equation}
\label{eq:lpkdv_master_characteristic}
 Q_{\mathrm{m}}= Q_6,
 \quad
 \mathbf v_{\mathrm{m}}
 =Q_{\mathrm{m}}\frac{\partial}{\partial u_{0,0}},
 \quad
 \mathbf v_i
 =Q_i\frac{\partial}{\partial u_{0,0}},
  \quad i=1,2,\ldots,5.
\end{equation}
Then, $\mathbf v_{\mathrm{m}}$ is a master symmetry of both $\mathbf v_4$ and $\mathbf v_5$. That is, the following  commutators generate two hierarchies of infinitely many generalized symmetries:
\begin{equation}
\label{eq:lpkdv_symmetry_hierarchies}
 \mathbf v_i,
 \quad
 [\mathbf v_{\mathrm{m}},\mathbf v_i],
 \quad
 [\mathbf v_{\mathrm{m}},
   [\mathbf v_{\mathrm{m}},\mathbf v_i]],
   \quad
   [\mathbf v_{\mathrm{m}},[\mathbf v_{\mathrm{m}},
   [\mathbf v_{\mathrm{m}},\mathbf v_i]]],
 \quad \ldots,
 \quad i=4,5,
\end{equation}
where the Lie bracket of two generalized vector fields is defined by
\begin{equation}
\label{eq:evolutionary_lie_bracket}
 [\mathbf v_i,\mathbf v_j]
 =
 \left(
   \textbf{pr}\,\mathbf v_i(Q_j)
   -\textbf{pr}\,\mathbf v_j(Q_i)
 \right)
 \frac{\partial}{\partial u_{0,0}}.
\end{equation}

\subsection{Three-point conditional symmetries}
\label{sec:lpkdv_three_point_conditional_symmetries}



We begin with the three-point case $k=1$ in
\eqref{eq:two_k_plus_one_characteristic} and consider the ansatz
\begin{equation}
\label{eq:lpkdv_affine_zero_set_ansatz}
 Q=a_{0,0}u_{0,0}+b_{0,0}u_{1,0}
   +c_{0,0}u_{0,1}+d_{0,0}-K,
\end{equation}
where $K$ is defined in \eqref{eq:lpkdv_solved_form},
and $a,b,c,d$ are real-valued functions of $m,n$.
We write $a_{i,j}=a(m+i,n+j)$, with analogous notation for $b,c,d$.

In the following, the values other than $u_{0,0}$ and $u_{1,0}$ are evaluated along the first route in Fig. \ref{fig:F_elimination_route}, by using the third equivalent condition in Prop. \ref{prop:2.1.}.
In particular, $u_{1,2}$ denotes $\widetilde u_{1,2}(u_{0,0},u_{1,0})$.

Substituting \eqref{eq:lpkdv_affine_zero_set_ansatz} into
\eqref{eq:qt}, which is equivalent to the conditional LSC,
we obtain
\begin{equation}
\label{eq:lpkdv_affine_shifted_zero_set}
 a_{1,1}u_{1,1}+b_{1,1}u_{2,1}+c_{1,1}u_{1,2}+d_{1,1}
 =u_{1,1}+\frac{1}{u_{2,1}-u_{1,2}}, 
\end{equation}
on solutions of $\mathcal A$ in \eqref{eq:three-point_augmented_system}.
After clearing the denominator, it becomes
\begin{equation}
\label{eq:lpkdv_affine_shifted_zero_set_expanded}
\begin{aligned}
  &b_{1,1}u_{2,1}^2-c_{1,1}u_{1,2}^2+(a_{1,1}-1)(u_{2,1}-u_{1,2})u_{1,1}\\
  &\quad+(c_{1,1}-b_{1,1})u_{2,1}u_{1,2}+d_{1,1}u_{2,1}-d_{1,1}u_{1,2}-1=0
  \text{ on solutions of $\mathcal A$.}
\end{aligned}
\end{equation}
In the following steps, we rewrite the left-hand side of \eqref{eq:lpkdv_affine_shifted_zero_set_expanded} using the relations along the route in Fig. \ref{fig:F_elimination_route}, so that it becomes a polynomial. Since requiring this polynomial to vanish on solutions of $\mathcal A$ gives a large system for $a,b,c,d$, we consider only some special cases.

\begin{itemize}
\item 
The first route determines $u_{2,0}$ from $\OS_m\!Q=0$
and then determines $u_{2,1}$ from $\OS_m\!F=0$.
The values therefore satisfy the following relation:
\begin{equation}
\begin{aligned}
\label{eq:lpkdv_affine_m_relation}
u_{2,1}
=u_{1,0}+\frac{1}{u_{2,0}-u_{1,1}}
&=a_{1,0}u_{1,0}+b_{1,0}u_{2,0}+c_{1,0}u_{1,1}+d_{1,0}
\\
&=a_{1,0}u_{1,0}
+b_{1,0}(u_{2,0}-u_{1,1})
+(b_{1,0}+c_{1,0})u_{1,1}+d_{1,0}.
\end{aligned}
\end{equation}
Eliminating $u_{2,0}$ from this equation using the relation $\OS_m\!F=0$, we obtain
\begin{equation}
\label{eq:lpkdv_affine_m_quadratic_relation_expanded}
\begin{aligned}
u_{2,1}^2 &= (a_{1,0}+1)u_{1,0}u_{2,1} + (b_{1,0}+c_{1,0})u_{1,1}u_{2,1} + d_{1,0}u_{2,1} \\
&\quad - a_{1,0}u_{1,0}^2 - (b_{1,0}+c_{1,0})u_{1,0}u_{1,1} - d_{1,0}u_{1,0} + b_{1,0}.
\end{aligned}
\end{equation}
\item 
Similarly, since $u_{0,2}$ is determined by the relation $\OS_n\! Q = 0$, and subsequently $u_{1,2}$ is determined by $\OS_n\!F = 0$, we obtain the following relations:
\begin{gather}
\begin{aligned}
\label{eq:lpkdv_affine_n_relation}
u_{1,2}
=u_{0,1}+\frac{1}{u_{1,1}-u_{0,2}}
&=a_{0,1}u_{0,1}+b_{0,1}u_{1,1}+c_{0,1}u_{0,2}+d_{0,1}
\\
&=a_{0,1}u_{0,1}
-c_{0,1}(u_{1,1}-u_{0,2})
+(b_{0,1}+c_{0,1})u_{1,1}+d_{0,1},
\end{aligned}
\\
%
\begin{aligned}
\label{eq:lpkdv_affine_n_quadratic_relation_expanded}
u_{1,2}^2 &= (a_{0,1}+1)u_{0,1}u_{1,2} + (b_{0,1}+c_{0,1})u_{1,1}u_{1,2} + d_{0,1}u_{1,2} 
\\
&\quad - a_{0,1}u_{0,1}^2 - (b_{0,1}+c_{0,1})u_{0,1}u_{1,1} - d_{0,1}u_{0,1} - c_{0,1}.
\end{aligned}
\end{gather}
\item 
 The value $u_{1,1}$ is determined by the relation $F=0$, preceded by the relation $Q=0$ which determines $u_{0,1}$. Thus, we have the following relation:
\begin{equation}
\label{eq:the_relation_for_u_11_using_F}
u_{1,1}
=u_{0,0}+\frac{1}{u_{1,0}-u_{0,1}}
=a_{0,0}u_{0,0}+b_{0,0}u_{1,0}+c_{0,0}u_{0,1}+d_{0,0}.
\end{equation}
\end{itemize}

In \eqref{eq:lpkdv_affine_shifted_zero_set_expanded}, substituting 
\eqref{eq:lpkdv_affine_m_quadratic_relation_expanded} and
\eqref{eq:lpkdv_affine_n_quadratic_relation_expanded}
to replace $u_{2,1}^{2}$ and $u_{1,2}^{2}$, and 
\eqref{eq:lpkdv_affine_m_relation} and
\eqref{eq:lpkdv_affine_n_relation}
for $u_{2,1}$ and $u_{1,2}$, respectively, and collecting terms according to
$(u_{2,0}-u_{1,1})(u_{1,1}-u_{0,2})$,
$u_{2,0}-u_{1,1}$, and $u_{1,1}-u_{0,2}$, 
we obtain
\begin{equation}\label{eq:3pt-red2}
\begin{aligned}
  0&=b_{1,0}c_{0,1}(b_{1,1}-c_{1,1})(u_{2,0}-u_{1,1})(u_{1,1}-u_{0,2})\\
   &\quad+b_{1,0}\Bigl[\bigl\{N-b_{1,1}(b_{0,1}+c_{0,1})\bigr\}u_{1,1}
      +b_{1,1}(a_{1,0}+1)u_{1,0}+(c_{1,1}-b_{1,1})a_{0,1}u_{0,1}\\
   &\quad\quad+b_{1,1}d_{1,0}+(c_{1,1}-b_{1,1})d_{0,1}+d_{1,1}\Bigr]
      (u_{2,0}-u_{1,1})\\
   &\quad+c_{0,1}\Bigl[\bigl\{N-c_{1,1}(b_{1,0}+c_{1,0})\bigr\}u_{1,1}
      +(b_{1,1}-c_{1,1})a_{1,0}u_{1,0}+c_{1,1}(a_{0,1}+1)u_{0,1}\\
   &\quad\quad+(b_{1,1}-c_{1,1})d_{1,0}+c_{1,1}d_{0,1}+d_{1,1}\Bigr]
      (u_{1,1}-u_{0,2})\\
   &\quad+\big\{\bigl(M u_{1,1}+a_{1,0}u_{1,0}-a_{0,1}u_{0,1}+d_{1,0}-d_{0,1}\bigr)\\
   &\quad\times\bigl(N u_{1,1}+b_{1,1}a_{1,0}u_{1,0}+c_{1,1}a_{0,1}u_{0,1}
      +b_{1,1}d_{1,0}+c_{1,1}d_{0,1}+d_{1,1}\bigr)\\
   &\quad+b_{1,1}b_{1,0}+c_{1,1}c_{0,1}-1\big\}
\end{aligned}
\end{equation}
on solutions of $\mathcal A$, where
\begin{equation}\label{eq:3pt-GL}
\begin{aligned}
  M&= b_{1,0}+c_{1,0}-b_{0,1}-c_{0,1},\\
  N&= a_{1,1}-1+b_{1,1}(b_{1,0}+c_{1,0})+c_{1,1}(b_{0,1}+c_{0,1}).
\end{aligned}
\end{equation}
For simplicity,
we assume that all four terms in \eqref{eq:3pt-red2} are functionally independent of each other. In particular, the fourth term is assumed to be of the following form so that it vanishes when the lpKdV equation is applied,
\begin{equation}
\label{eq:the_remaining_part_vanishing}
\begin{aligned}
&\bigl(
 M u_{1,1}
 +a_{1,0}u_{1,0}-a_{0,1}u_{0,1}
 +d_{1,0}-d_{0,1}
 \bigr)
\\
&\quad{}\times
 \bigl(
 N u_{1,1}
 +b_{1,1}a_{1,0}u_{1,0}
 +c_{1,1}a_{0,1}u_{0,1}
 +b_{1,1}d_{1,0}+c_{1,1}d_{0,1}+d_{1,1}
 \bigr)
\\
&\quad{}+b_{1,1}b_{1,0}+c_{1,1}c_{0,1}-1
\\
&=\lambda\bigl\{(u_{1,1}-u_{0,0})(u_{1,0}-u_{0,1})-1\bigr\},
\end{aligned}
\end{equation}
where $\lambda=\lambda(m,n)$. Note that these assumptions are sufficient but not necessary.
Substituting \eqref{eq:the_relation_for_u_11_using_F} into the first three coefficients in \eqref{eq:3pt-red2} and into \eqref{eq:the_remaining_part_vanishing},
and comparing the coefficients of the monomials in $u_{0,0}, u_{1,0}, u_{0,1}$, we obtain the following 19 determining equations for $a, b, c, d$:
\begin{subequations}\label{eq:3pt-DE}
\begin{align}
  &b_{1,0}c_{0,1}(b_{1,1}-c_{1,1})=0, \label{eq:3pt-DE-a}\\
  &a_{0,0}b_{1,0}\bigl[N-b_{1,1}(b_{0,1}+c_{0,1})\bigr]=0,
   \label{eq:3pt-DE-b}\\
  &b_{1,0}\bigl[b_{0,0}\{N-b_{1,1}(b_{0,1}+c_{0,1})\}
   +b_{1,1}(a_{1,0}+1)\bigr]=0, \label{eq:3pt-DE-c}\\
  &b_{1,0}\bigl[c_{0,0}\{N-b_{1,1}(b_{0,1}+c_{0,1})\}
   +(c_{1,1}-b_{1,1})a_{0,1}\bigr]=0, \label{eq:3pt-DE-d}\\
  &b_{1,0}\bigl[d_{0,0}\{N-b_{1,1}(b_{0,1}+c_{0,1})\}
   +b_{1,1}d_{1,0}+(c_{1,1}-b_{1,1})d_{0,1}+d_{1,1}\bigr]=0,
   \label{eq:3pt-DE-e}\\
  &a_{0,0}c_{0,1}\bigl[N-c_{1,1}(b_{1,0}+c_{1,0})\bigr]=0,
   \label{eq:3pt-DE-f}\\
  &c_{0,1}\bigl[b_{0,0}\{N-c_{1,1}(b_{1,0}+c_{1,0})\}
   +(b_{1,1}-c_{1,1})a_{1,0}\bigr]=0, \label{eq:3pt-DE-g}\\
  &c_{0,1}\bigl[c_{0,0}\{N-c_{1,1}(b_{1,0}+c_{1,0})\}
   +c_{1,1}(a_{0,1}+1)\bigr]=0, \label{eq:3pt-DE-h}\\
  &c_{0,1}\bigl[d_{0,0}\{N-c_{1,1}(b_{1,0}+c_{1,0})\}
   +(b_{1,1}-c_{1,1})d_{1,0}+c_{1,1}d_{0,1}+d_{1,1}\bigr]=0,
   \label{eq:3pt-DE-i}\\
  &a_{0,0}^2MN=0, \label{eq:3pt-DE-j}\\
  &a_{0,0}M(b_{0,0}N+b_{1,1}a_{1,0})
   +a_{0,0}N(b_{0,0}M+a_{1,0})=\lambda(a_{0,0}-1),
   \label{eq:3pt-DE-k}\\
  &a_{0,0}M(c_{0,0}N+c_{1,1}a_{0,1})
   +a_{0,0}N(c_{0,0}M-a_{0,1})=-\lambda(a_{0,0}-1),
   \label{eq:3pt-DE-l}\\
  &(b_{0,0}M+a_{1,0})(b_{0,0}N+b_{1,1}a_{1,0})=\lambda b_{0,0},
   \label{eq:3pt-DE-m}\\
  &(b_{0,0}M+a_{1,0})(c_{0,0}N+c_{1,1}a_{0,1})
   +(c_{0,0}M-a_{0,1})(b_{0,0}N+b_{1,1}a_{1,0})
   =\lambda(c_{0,0}-b_{0,0}), \label{eq:3pt-DE-n}\\
  &(c_{0,0}M-a_{0,1})(c_{0,0}N+c_{1,1}a_{0,1})=-\lambda c_{0,0},
   \label{eq:3pt-DE-o}\\
  &a_{0,0}M\bigl(d_{0,0}N+b_{1,1}d_{1,0}+c_{1,1}d_{0,1}+d_{1,1}\bigr)
   +a_{0,0}N\bigl(d_{0,0}M+d_{1,0}-d_{0,1}\bigr)=0,
   \label{eq:3pt-DE-p}\\
  &(b_{0,0}M+a_{1,0})\bigl(d_{0,0}N+b_{1,1}d_{1,0}+c_{1,1}d_{0,1}
   +d_{1,1}\bigr)\nonumber\\
  &\quad+(b_{0,0}N+b_{1,1}a_{1,0})\bigl(d_{0,0}M+d_{1,0}-d_{0,1}\bigr)
   =\lambda d_{0,0}, \label{eq:3pt-DE-q}\\
  &(c_{0,0}M-a_{0,1})\bigl(d_{0,0}N+b_{1,1}d_{1,0}+c_{1,1}d_{0,1}
   +d_{1,1}\bigr)\nonumber\\
  &\quad+(c_{0,0}N+c_{1,1}a_{0,1})\bigl(d_{0,0}M+d_{1,0}-d_{0,1}\bigr)
   =-\lambda d_{0,0}, \label{eq:3pt-DE-r}\\
    &\lambda=
1-b_{1,1}b_{1,0}-c_{1,1}c_{0,1}
-\bigl(
 d_{0,0}M+d_{1,0}-d_{0,1}
 \bigr)
 \bigl(
 d_{0,0}N
 +b_{1,1}d_{1,0}+c_{1,1}d_{0,1}+d_{1,1}
 \bigr).\label{eq:3pt-DE-0}
\end{align}
\end{subequations}
Equations \eqref{eq:3pt-DE-a}, \eqref{eq:3pt-DE-b}--\eqref{eq:3pt-DE-e}, and \eqref{eq:3pt-DE-f}--\eqref{eq:3pt-DE-i} state that the coefficients of $(u_{2,0}-u_{1,1})(u_{1,1}-u_{0,2})$, $u_{2,0}-u_{1,1}$, and $u_{1,1}-u_{0,2}$ in \eqref{eq:3pt-red2} vanish, respectively.
The remaining equations follow from the identity \eqref{eq:the_remaining_part_vanishing}. In the following, we provide some nontrivial particular solutions of the system \eqref{eq:3pt-DE}.

\begin{description}
\item[Case 1.] $b(m,n) \neq 0$, $c(m,n) \neq 0$. The coefficients are determined as
  \begin{equation}\label{eq:3pt-case1}
    a(m,n)=-1,\quad b(m,n)=c(m,n)=\mu^{(-1)^{m+n}},\quad
    d(m,n)=\frac{\eta}{2\mu}\bigl\{\mu-1+(\mu+1)(-1)^{m+n}\bigr\},
  \end{equation}
  where $\mu\neq0$ and $\eta$ are constants.
\item[Case 2.] $b(m,n)= 0$, $c(m,n)\neq  0$.
The determining equations force $a(m,n)=0$ and $c(m,n)=C(n)^{(-1)^m}$,
where $C(n)$ is an arbitrary nowhere-vanishing function of $n$.
Moreover, at each lattice point, either of the following two conditions holds:
\begin{equation}
    d_{1,0}=-c_{1,0}d_{0,0}, \label{2a}
\end{equation}
or
\begin{equation}
 d_{1,0}\neq -c_{1,0}d_{0,0},\quad  c_{1,0}=c_{0,1},\quad d_{1,0}=d_{0,1}, \quad
     d_{1,1}=d_{0,0}.\label{2b}
\end{equation}
\begin{itemize}
\item
  If \eqref{2a} holds at every lattice point, then
  \begin{equation}\label{eq:3pt-case2a}
    d(m,n)=\frac{D(n)}{2}\bigl\{1+(-1)^m\bigr\}
          -\frac{D(n)}{2C(n)}\bigl\{1-(-1)^m\bigr\}
  \end{equation}
  for an arbitrary function $D(n)$. 
\item
  If \eqref{2b} holds at every lattice point, then $C(n)=\mu^{(-1)^n}$, and
  \begin{equation}\label{eq:3pt-case2b}
    c(m,n)=\mu^{(-1)^{m+n}},\quad
    d(m,n)=\frac{\eta_1+\eta_2}{2}+\frac{\eta_1-\eta_2}{2}(-1)^{m+n},
  \end{equation}
  where $\mu\neq0$, and $\eta_1$ and $\eta_2$ are constants. 
\end{itemize}
\item[Case 3.] $b(m,n)\neq0$, $c(m,n)=0$.
Similarly, $a(m,n)=0$ and $b(m,n)=B(m)^{(-1)^n}$ for an arbitrary nowhere-vanishing function $B(m)$, and at each lattice point, either of the following two conditions holds:
\begin{equation}
d_{0,1}=-b_{0,1}d_{0,0}, \label{3a}
\end{equation}
or
\begin{equation}
   d_{0,1}\neq-b_{0,1}d_{0,0},\quad  b_{1,0}=b_{0,1},\quad d_{1,0}=d_{0,1}, \quad
       d_{1,1}=d_{0,0}. \label{3b}
\end{equation}
\begin{itemize}
    \item
  If \eqref{3a} holds at every lattice point, then
  \begin{equation}
  d(m,n)=\frac{D(m)}{2}\{1+(-1)^n\}-\frac{D(m)}{2B(m)}\{1-(-1)^n\}
  \end{equation}
  for an arbitrary function $D(m)$.
  \item
  If \eqref{3b} holds at every lattice point, then $B(m)=\mu^{(-1)^m}$, so that
  \begin{equation}
  b(m,n)=\mu^{(-1)^{m+n}}
  \end{equation}
  and $d$ is the same as in \eqref{eq:3pt-case2b}.
  \end{itemize}
\item[Case 4.] $b(m,n)=0,c(m,n)=0$.
We assume that the ISC is nontrivial.
Then the determining equations imply that $a(m,n)$ depends only on $m+n$,
and that $a(m,n)$ either vanishes identically or vanishes nowhere.
We consider the following three subcases.

\begin{description}

\item[4.1] When $a(m,n)=0$,
 $d(m,n)$ is any solution of the lpKdV equation, i.e.,
\begin{equation}\label{eq:3pt-case41}
 (d_{1,1}-d_{0,0})(d_{1,0}-d_{0,1})=1.
\end{equation}

\item[4.2] When $a(m,n)=1$, $d(m,n)$ is any nowhere-vanishing solution of
\begin{equation}\label{eq:3pt-case42}
 d_{1,0}-d_{0,1}
 =
 \frac{1}{d_{1,1}}-\frac{1}{d_{0,0}}.
\end{equation}
The nonvanishing of $d(m,n)$ is required for the ISC to be nontrivial.

\item[4.3] 
Otherwise,
$d(m,n)$ satisfies
\begin{equation}\label{eq:3pt-case43}
  d_{1,0}=d_{0,1},\quad
  a_{0,0}a_{1,0}d_{1,1}=d_{0,0}
  \quad\text{if }a(m,n)\neq1,
\end{equation}
and
\begin{equation}\label{eq:3pt-case44-cond}
  d_{1,1}\left(
    \frac{a_{1,0}}{d_{0,0}}+d_{1,0}-d_{0,1}
  \right)=1
  \quad\text{if }a(m,n)=1.
\end{equation}
The coefficient $a(m,n)$ takes one of the following two forms.

\begin{enumerate}[label=(\roman*)]
\item If $a_{0,0}a_{1,0}=1$ holds, then
\begin{equation}\label{eq:3pt-A-per}
 a(m,n)=\mu^{(-1)^{m+n}},
 \quad \mu\neq 0,1,
\end{equation}
and
\begin{equation}
 d(m,n)
 =
 \frac{\eta_1+\eta_2}{2}
 +\frac{\eta_1-\eta_2}{2}(-1)^{m+n}
\end{equation}
with constants $\eta_1,\eta_2$.

\item If $a_{0,0}a_{1,0}\neq1$, then
\begin{equation}\label{eq:3pt-A-rat}
  a(m,n)=
  \left\{
  \begin{aligned}
    &\dfrac{\ell+\nu_1}{\ell+\nu_0},
      && m+n=2\ell,\\[8pt]
    &\dfrac{\ell+1+\nu_0}{\ell+\nu_1},
      && m+n=2\ell+1,
  \end{aligned}
  \right.
  \quad
  \nu_0,\nu_1\not\in\mathbb Z,
  \quad \ell\in\mathbb Z.
\end{equation}
The coefficient $d(m,n)$ can then be directly calculated using either \eqref{eq:3pt-case43} or \eqref{eq:3pt-case44-cond}. The details are omitted here.
\end{enumerate}
\end{description}
\end{description}

\subsection{
\texorpdfstring{$(2k+1)$}{(2k+1)}-point conditional symmetries}
\label{sec:lpkdv_higher_point_conditional_symmetries}

We first consider $k\geq2$, while the case $k=1$ is treated in Remark \ref{rem:3_2}. We choose the initial values as in \eqref{eq:ivk}, and evaluate the other values along the recursive route that determines $\widetilde u_{1,k+1}$ using $\OS_n^k \!F=0$ (see Prop. \ref{prop:general_equivalence}).
Throughout this subsection, $u_{1,k+1}$ denotes this value.

Consider the ansatz
\begin{equation}
\label{eq:lpkdv_higher_ansatz_first}
 Q=a u_{k,0}+b-u_{0,k-1}
   -\frac{1}{u_{1,k-1}-u_{0,k}},
 \quad a,b\in\mathbb R,\quad a\neq0,
\end{equation}
where $u_{1,k-1}$ is viewed as a function of the initial values by using the lpKdV equation \eqref{eq:lpkdv_solved_form} and its $n$-shifts. 
Thus $Q$ has the form \eqref{eq:two_k_plus_one_characteristic} and satisfies \eqref{eq:nondegeneracy_condition_for_higher_order_Q}, since
\begin{equation}
 \frac{\partial Q}{\partial u_{k,0}}=a\neq0,
 \quad
 \frac{\partial Q}{\partial u_{0,k}}
 =-\frac{1}{(u_{1,k-1}-u_{0,k})^2}\neq0.
\end{equation}
By Prop. \ref{prop:general_equivalence},
the conditional LSC is
equivalent to the third condition, i.e.,
\begin{equation}
\label{eq:lpkdv_higher_shifted_zero_set_first}
 (a u_{k+1,1}+b-u_{1,k})
 (u_{2,k}-u_{1,k+1})-1=0 \text{ on solutions of $\mathcal A$}.
\end{equation}
As in the three-point case, we apply the lpKdV equation, the ISC $Q=0$, and their shifts along the recursive route to the left-hand side
of \eqref{eq:lpkdv_higher_shifted_zero_set_first}, and obtain
\begin{equation}
\label{eq:lpkdv_higher_first_residual}
\begin{aligned}
(a u_{k+1,1}+b-u_{1,k})
 (u_{2,k}-u_{1,k+1})-1
 &=a^2(u_{k+1,1}-u_{k,0})(u_{k+1,0}-u_{k,1})-1
 \\
 &=a^2-1,
 \end{aligned}
\end{equation}
where the last equality follows from $\OS_m^k\!F=0$.
Consequently, the conditional LSC holds if and only if
\begin{equation}
\label{eq:lpkdv_higher_a_first}
 a=\pm1,
 \quad b\in\mathbb R.
\end{equation}
We therefore obtain the characteristics
\begin{equation}
\label{eq:lpkdv_higher_characteristic_first}
 Q=\pm u_{k,0}+b-u_{0,k-1}
   -\frac{1}{u_{1,k-1}-u_{0,k}},
\end{equation}
where $b$ is arbitrary.

\begin{rem}
Interchanging the roles of $m$ and $n$ in \eqref{eq:lpkdv_higher_ansatz_first},
we can also consider the ansatz
\begin{equation}
\label{eq:lpkdv_higher_ansatz_second}
 Q=a u_{0,k}+b-u_{k-1,0}
   -\frac{1}{u_{k,0}-u_{k-1,1}},\quad a\neq0.
\end{equation}
Here $u_{k-1,1}$ denotes the function of the initial values obtained from the lpKdV equation \eqref{eq:lpkdv_solved_form} and its $m$-shifts.
A similar calculation along the same recursive route shows that the
conditional LSC holds if and only if $a=\pm1$, with $b$ arbitrary. That is, 
\begin{equation}
\label{eq:lpkdv_higher_characteristic_second}
 Q=\pm u_{0,k}+b-u_{k-1,0}
   -\frac{1}{u_{k,0}-u_{k-1,1}}.
\end{equation}
\end{rem}

\begin{rem}
\label{rem:3_2}

When $k=1$, the characteristics \eqref{eq:lpkdv_higher_characteristic_first} and \eqref{eq:lpkdv_higher_characteristic_second} reduce to \begin{equation}
\label{eq:lpkdv_higher_k1_ansatze}
 Q=\pm u_{1,0}+b-K,
 \quad
 Q=\pm u_{0,1}+b-K.
\end{equation}
They correspond to Cases 3 and 2 with constant coefficients in the three-point ansatz, which were considered in Section \ref{sec:lpkdv_three_point_conditional_symmetries}.
\end{rem}

\paragraph{Reductions.}
On solutions of the lpKdV equation \eqref{eq:lpkdv_equation}, the two ISCs are
\begin{equation}
\label{eq:lpkdv_higher_side_conditions}
 u_{1,k}=\pm u_{k,0}+b,
 \quad
 u_{k,1}=\pm u_{0,k}+b.
\end{equation}
These conditions have the form
\begin{equation}
 u_{s_1,s_2}=T(u),
 \quad T(u)=\pm u+b,
\end{equation}
with $(s_1,s_2)=(1-k,k)$ and $(s_1,s_2)=(k,1-k)$,
respectively. Such reductions were considered in
\cite{OrmerodVanDerKampHietarintaQuispel2014}, where $T$ is called the twist.

For example, for $k\geq2$, the second reduction with 
the plus sign
is compatible with a subfamily of the known one-soliton solutions of the lpKdV equation
\cite{HietarintaZhang2009}.
In more detail, let $p>q>\kappa>0$ satisfy
\begin{equation}
 p^2-q^2=1,
 \quad
 \left(\frac{p+\kappa}{p-\kappa}\right)^k
 =
 \left(\frac{q+\kappa}{q-\kappa}\right)^{k-1},
\end{equation}
and let $b=kp-(k-1)q$. Then the one-soliton solution
\begin{equation}
 u(m,n)
 =
 pm+qn+r+\frac{2\kappa}{1+\rho(m,n)}
\end{equation}
 satisfies both \eqref{eq:lpkdv_equation} and the ISC $u_{k,1}=u_{0,k}+b$, where
\begin{equation}
 \rho(m,n)
 =
 \rho_0
 \left(\frac{p+\kappa}{p-\kappa}\right)^m
 \left(\frac{q+\kappa}{q-\kappa}\right)^n,
\end{equation}
and $r$ and $\rho_0>0$ are arbitrary constants.

\subsection{Another family of \texorpdfstring{$(2k+1)$}{(2k+1)}-point conditional symmetries}
\label{sec:lpkdv_higher_point_difference_ansatz}

In the following, we consider $k\geq2$ only.
We use the initial values \eqref{eq:ivk} and the same recursive route as in the previous subsection. In particular, $u_{1,k+1}$ denotes the value $\widetilde u_{1,k+1}$ obtained from $\OS_n^k\!F=0$.

The difference $u_{1,k-1}-u_{0,k}$ was introduced in the previous nonlinear ansatz \eqref{eq:lpkdv_higher_ansatz_first},
and now we consider
a linear ansatz 
that depends on this difference and the analogous difference $u_{k,0}-u_{k-1,1}$ as follows:
\begin{equation}
\label{eq:lpkdv_higher_difference_zero_set_ansatz}
 Q=u_{k,0}-u_{k-1,1}
   -a_{0,0}(u_{1,k-1}-u_{0,k}), 
\end{equation}
where $a(m,n)\neq0$. 
Here $u_{k-1,1}$ and $u_{1,k-1}$ are also viewed as functions of the initial values by using
\eqref{eq:lpkdv_solved_form} and its $m$- and $n$-shifts, respectively, so that $Q$ has the form \eqref{eq:two_k_plus_one_characteristic} and satisfies \eqref{eq:nondegeneracy_condition_for_higher_order_Q}, since
\begin{equation}
 \frac{\partial Q}{\partial u_{k,0}}=1,
 \quad
 \frac{\partial Q}{\partial u_{0,k}}=a_{0,0}\neq0.
\end{equation}

By the third condition in \eqref{eq:lpKdV_cond_LSC_equiv}, the conditional LSC is equivalent to
\begin{equation}
\label{eq:lpkdv_higher_difference_twice_shifted_relation}
 u_{k+1,1}-u_{k,2}
 -a_{1,1}(u_{2,k}-u_{1,k+1})=0 \text{ on solutions of $\mathcal A$}. 
\end{equation}
To simplify the notation, we introduce
\begin{equation}
\label{eq:lpkdv_higher_difference_variables}
 R_{i,j}=u_{1+i,k-1+j}-u_{i,k+j}.
\end{equation}
Applying the ISC $Q=0$, the lpKdV equation, and their shifts along the recursive route, we can rewrite \eqref{eq:lpkdv_higher_difference_twice_shifted_relation} on solutions of $\mathcal A$ as
\begin{equation}
\label{eq:lpkdv_higher_difference_determining_equation}
 0={}
 (a_{0,0}-a_{1,1})R_{0,0}
 +\left(
     \frac{1}{a_{1,0}R_{1,0}}
     -\frac{a_{1,1}}{R_{1,0}}
   \right)
 -\left(
     \frac{1}{a_{0,1}R_{0,1}}
     -\frac{a_{1,1}}{R_{0,1}}
   \right).
\end{equation}
%
For simplicity, we consider the sufficient conditions
\begin{equation}
\label{eq:lpkdv_higher_difference_coefficient_relations}
 a_{1,1}=a_{0,0},\quad
 a_{1,0}=a_{0,1}=\frac{1}{a_{1,1}},
\end{equation}
which can immediately be solved, and we have
\begin{equation}
\label{eq:lpkdv_higher_difference_coefficient_solution}
 a(m,n)=c^{(-1)^{m+n}},
 \quad c\neq 0.
\end{equation}
Therefore, 
we obtain the characteristic
\begin{equation}
\label{eq:lpkdv_higher_difference_characteristic}
 Q=u_{k,0}-u_{k-1,1}-c^{(-1)^{m+n}}(u_{1,k-1}-u_{0,k}).
\end{equation}


\paragraph{Reductions.}
We introduce the coordinates
\begin{equation}
\label{eq:lpkdv_difference_reduction_coordinates}
 s=m+n,\quad t=m,\quad U(s,t)=u(m,n).
\end{equation}
The lpKdV equation and the ISC $Q=0$ with $Q$ given by
\eqref{eq:lpkdv_higher_difference_characteristic} become
\begin{align}
\label{eq:lpkdv_difference_reduction_potential}
 U(s+2,t+1)-U(s,t)
 &=
 \frac{1}{U(s+1,t+1)-U(s+1,t)},
 \\[8pt]
\label{eq:lpkdv_difference_reduction_constraint}
 U(s,t+k)-U(s,t+k-1)
 &=
 c^{(-1)^{s-k}}
 \bigl(U(s,t+1)-U(s,t)\bigr),
\end{align}
respectively. 
The ISC \eqref{eq:lpkdv_difference_reduction_constraint} implies that
$U(s,t+k-1)-c^{(-1)^{s-k}}U(s,t)$
is independent of $t$.
It can therefore be integrated as
\begin{equation}
\label{eq:lpkdv_difference_reduction_twist}
 U(s,t+k-1)
 =
 c^{(-1)^{s-k}}U(s,t)+\beta(s)
\end{equation}
for some function $\beta(s)$.
Shifting \eqref{eq:lpkdv_difference_reduction_potential} $k-1$ times in the $t$-direction and using \eqref{eq:lpkdv_difference_reduction_twist}, we obtain a necessary condition for \eqref{eq:lpkdv_difference_reduction_potential}, which is $\beta(s+2)=\beta(s)$. Its general solution is
\begin{equation}
\label{eq:lpkdv_difference_reduction_period_two}
 \beta(s)=
 \frac{\beta_0+\beta_1}{2}
 +\frac{\beta_0-\beta_1}{2}(-1)^s
\end{equation}
for constants $\beta_0, \beta_1$. For each fixed $s$, we write
$t=j+h(k-1)$ with $0\leq j\leq k-2$ and $h\in\mathbb Z$.
Defining $f^j(s) = U(s,j)$
and solving the $(k-1)$-th order O$\Delta$E \eqref{eq:lpkdv_difference_reduction_twist}, we obtain
\begin{equation}
\label{eq:lpkdv_difference_ISC_general_solution}
 U(s,t)=\left\{
 \begin{aligned}
 &c^{h(-1)^{s-k}}f^j(s)
 +\left(\sum_{l=0}^{h-1}c^{l(-1)^{s-k}} \right)\beta(s),\quad & h>0,\\[4pt]
 &f^j(s), \quad & h=0,\\[4pt]
 &c^{h(-1)^{s-k}}f^j(s)-\left(\sum_{l=1}^{-h}c^{-l(-1)^{s-k}} \right)\beta(s), \quad & h<0,
\end{aligned}
 \right.
\end{equation}
where $\beta(s)$ is given by \eqref{eq:lpkdv_difference_reduction_period_two}, and $f^0(s),\ldots,f^{k-2}(s)$ are
 functions to be determined.
Substituting \eqref{eq:lpkdv_difference_ISC_general_solution} into
\eqref{eq:lpkdv_difference_reduction_potential} yields a system of O$\Delta$Es for determining these functions.
Solving these equations yields solutions of the lpKdV equation.

\medskip
\emph{(1) The case $k=2$.}
For $c=1$, the solution \eqref{eq:lpkdv_difference_ISC_general_solution} becomes
\begin{equation}
 U(s,t)=f^0(s)+t\beta(s),
\end{equation}
and \eqref{eq:lpkdv_difference_reduction_potential} gives rise to a linear O$\Delta$E for $f^0(s)$ as follows 
\begin{equation}
 f^0(s+2)-f^0(s)
 =
 \frac{1}{\beta(s+1)}-\beta(s).
\end{equation}
Solving this O$\Delta$E and returning to the original coordinates leads to the general solution
\begin{equation}
\label{eq:lpkdv_difference_k2_unit_solution}
 u(m,n)=
 \left\{
 \begin{aligned}
 &\gamma_0+m\beta_0
 +\frac{m+n}{2}
  \left(\frac1{\beta_1}-\beta_0\right),
 &m+n\text{ even},\\[4pt]
 &\gamma_1+m\beta_1
 +\frac{m+n-1}{2}
  \left(\frac1{\beta_0}-\beta_1\right),
 &m+n\text{ odd},
 \end{aligned}
 \right.
\end{equation}
where $\gamma_0,\gamma_1,\beta_0,\beta_1$ are arbitrary constants subject to $\beta_0\beta_1\neq0$.


For $c\neq1$, 
a similar procedure gives the solution
\begin{equation}
\label{eq:lpkdv_difference_k2_nonunit_solution}
 u(m,n)=
 \left\{
 \begin{aligned}
 &\frac{\beta_0}{1-c}
 +\sigma_0 c^m \lambda^{(m+n)/2},
 &m+n\text{ even},\\[4pt]
 &\frac{\beta_1}{1-c^{-1}}
 +\sigma_1 c^{-m} \lambda^{-(m+n-1)/2},
 &m+n\text{ odd},
 \end{aligned}
 \right.
\end{equation}
where the constants $\sigma_0$ and $\sigma_1$ satisfy
\begin{equation}
\sigma_0\sigma_1
 =
 -\frac{c}{(c-1)(c\lambda-1)},
 \quad
 \lambda\neq0,\quad c\lambda\neq1.
\end{equation}

\medskip
\emph{(2) The case $k=3$.}
Now 
$f^0(s)$ and $f^1(s)$ satisfy the following nonlinear system of O$\Delta$Es
\begin{subequations}
\label{eq:nonlinear_system}
\begin{align}
 f^1(s+2)-f^0(s)
 &=
 \frac{1}{f^1(s+1)-f^0(s+1)},
 \label{eq:nonlinear_system_1}
 \\[6pt]
 c^{(-1)^{s+1}}f^0(s+2)-f^1(s)+\beta(s)
 &=
 \frac{1}{
 c^{(-1)^s}f^0(s+1)-f^1(s+1)+\beta(s+1)
 }.
 \label{eq:nonlinear_system_2}
\end{align}
\end{subequations}

Let us first consider the case $c=1$. 
With $w(s)$ defined by
\begin{equation}
\label{eq:defn_of_w}
 w(s)=\frac{2(f^1(s)-f^0(s))}{\beta(s)}-1,
\end{equation}
the system \eqref{eq:nonlinear_system} reduces to the McMillan map
\begin{equation}\label{MM}
 w(s+2)+w(s)
 =
 -\frac{8}{\beta(s)\beta(s+1)}
 \frac{w(s+1)}{1-w(s+1)^2},
\end{equation}
which is autonomous since $\beta(s+2)=\beta(s)$, and hence 
\begin{equation}
    \beta(s+1)\beta(s+2)=  \beta(s+1)\beta(s)=\beta_1 \beta_0.
\end{equation}
The McMillan map is a special Quispel--Roberts--Thompson (QRT) map, and its general solution can be expressed in terms of the Jacobi elliptic functions 
\cite{papageorgiou1990integrable,HietarintaJoshiNijhoff2016}. The Lax pair of the McMillan map \eqref{MM} satisfies the so-called Lax equation \cite{iatrou2001integrable,papageorgiou1990integrable} 
\begin{equation}
\label{eq:zero_curvature_cond}
    \mathcal L(s+1;\zeta) \mathcal M(s;\zeta)=\mathcal M(s;\zeta)\mathcal L(s;\zeta),
\end{equation} 
where $\zeta$ is an arbitrary spectral parameter, 
and the Lax matrices $\mathcal{L}(s;\zeta)$ and $\mathcal{M}(s;\zeta)$ are respectively given by
\begin{equation*}
\begin{aligned}
    \mathcal L(s;\zeta) &=\left(\begin{array}{cccc}
        \frac{4}{\beta(s)\beta(s+1)} & 1+w(s+1) & 1 & 0\\[8pt]
        0 & 0 & 1-w(s) & 1 \\[8pt]
        \zeta & 0 &   \frac{4}{\beta(s)\beta(s+1)} & 1-w(s+1) \\[8pt]
        \zeta(1+w(s)) & \zeta & 0 & 0
    \end{array}
    \right)
        \end{aligned}
\end{equation*} 
and 
\begin{equation*}
\begin{aligned}
    \mathcal M(s;\zeta)&=\left(\begin{array}{cccc}
        \frac{4}{\beta(s)\beta(s+1)} \frac{1}{1+w(s+1)} & 1 & 0 & 0\\[8pt]
        0 & 0 & 1 & 0 \\[8pt]
        0 & 0 &   \frac{4}{\beta(s)\beta(s+1)}\frac{1}{1-w(s+1)} & 1 \\[8pt]
        \zeta & 0 & 0 & 0
    \end{array}
    \right).
    \end{aligned}
\end{equation*} 
By substituting  \eqref{eq:defn_of_w} into either \eqref{eq:nonlinear_system_1} or  \eqref{eq:nonlinear_system_2}, we obtain the following second-order linear O$\Delta$Es for $f^0(s)$ and $f^1(s)$:
\begin{equation}\label{f0f1}
\begin{aligned}
 f^0(s+2)-f^0(s)
 &=
 \frac{2}{\beta(s+1)(1+w(s+1))}
 -\frac{\beta(s)}{2}(1+w(s+2)),
 \\[6pt]
 f^1(s+2)-f^1(s)
 &=
 \frac{2}{\beta(s+1)(1+w(s+1))}
 -\frac{\beta(s)}{2}(1+w(s)).
\end{aligned}
\end{equation}
Solving these equations yields $f^0(s)$ and $f^1(s)$, from which we can finally recover the solution  $U(s,t)$ in \eqref{eq:lpkdv_difference_ISC_general_solution} and hence $u(m,n)$ of the lpKdV equation.  

If $c\neq 1$, by defining the invertible linear change of variables 
\begin{equation}
\label{eq:x_y_f_linear_relation}
\begin{aligned}
x(s)&=f^1(s)-f^0(s),\\[4pt]
y(s)&=c^{(-1)^{s+1}}f^0(s)-f^1(s)+\beta(s),
        \end{aligned}
\end{equation}
the system \eqref{eq:nonlinear_system} becomes a birational volume-preserving map:
\begin{equation}
\label{eq:4dim_volume_preserving_mapping}
    \begin{aligned}
x(s) -\frac{1}{x(s+1)}&=
y(s+2)-\frac{1}{y(s+1)},
\\[4pt]
x(s+2)-\frac{1}{x(s+1)}
&=c^{(-1)^s}
\left(
y(s)-\frac{1}{y(s+1)}\right).
    \end{aligned}
\end{equation}
The corresponding Lax equation reads
\begin{equation}
\label{eq:the_discrete_lax_eq}
\mathcal{L}(s+1;\zeta) \mathcal M(s;\zeta)= \mathcal M(s;\zeta) \mathcal L(s;\zeta),
\end{equation}
where the Lax matrices $\mathcal L(s;\zeta)$ and $\mathcal M(s;\zeta)$ are given by
\begin{equation}
\label{4dim_volume_preserving_mapping_Lax_pair}
 \mathcal L(s;\zeta)
 =
 c^{\frac{(-1)^s-1}{2}} \mathcal  J(s;\zeta)\mathcal K(s;\zeta),
 \quad
\mathcal M(s;\zeta)
 =
 \begin{pmatrix}
  -\frac{1}{x(s+1)} & -\zeta \\[8pt]
  1 & x(s+1)
 \end{pmatrix},
\end{equation}
with
\begin{equation*}
  \mathcal J(s;\zeta)
 =
 \begin{pmatrix}
  c^{(-1)^{s+1}}(\zeta-1)-x(s+1)y(s) & -\zeta x(s+1)\\[8pt]
  y(s) & \zeta
 \end{pmatrix},
 \quad
 \mathcal K(s;\zeta)
 =
 \begin{pmatrix}
  \zeta-1-x(s)y(s+1) & -\zeta y(s+1)\\[8pt]
  x(s) & \zeta
 \end{pmatrix}.
\end{equation*}
This is a special case of the general $k\geq 3$ result discussed below, with detailed derivations provided in Appendix \ref{app:lax_derivation}.


\begin{rem}\label{rem:c}
%
Although we have discussed the cases $c=1$ and $c\neq 1$ separately, the former can in fact be recovered by taking the limit $c\to 1$ in the latter.

In the limit $c\to1$, the Lax pair \eqref{4dim_volume_preserving_mapping_Lax_pair}
yields \eqref{eq:4dim_volume_preserving_mapping} with $c=1$, namely, 
\begin{equation}
\begin{aligned}
\label{eq:4dim_volume_preserving_mapping_cequ1}
 x(s)-\frac{1}{x(s+1)}&=y(s+2)-\frac{1}{y(s+1)},\\[8pt]
 x(s+2)-\frac{1}{x(s+1)}&=y(s)-\frac{1}{y(s+1)}.
 \end{aligned}
\end{equation}
The transformation \eqref{eq:x_y_f_linear_relation} is no
longer invertible when $c=1$. Nevertheless, it yields the additional constraint for $x(s),y(s)$ as
\begin{equation}
\label{eq:constraint_x_y}
x(s)+y(s)=\beta(s),
\end{equation}
which allows us to reduce
\eqref{eq:4dim_volume_preserving_mapping_cequ1} to
\begin{equation}
\label{eq:4dim_volume_preserving_mapping_cequ1_2}
 x(s+2)+x(s)-\beta(s)
 =
 \frac{1}{x(s+1)}+\frac{1}{x(s+1)-\beta(s+1)}.
\end{equation}
By defining 
\begin{equation}\label{xw}
    x(s)=\beta(s)\frac{1+w(s)}{2},
\end{equation}
Eq. 
\eqref{eq:4dim_volume_preserving_mapping_cequ1_2} recovers the McMillan map \eqref{MM}.
Consequently, \eqref{4dim_volume_preserving_mapping_Lax_pair} with $c=1$ is also a Lax pair for \eqref{MM} under the conditions \eqref{eq:constraint_x_y} and \eqref{xw}. 

Finally, the functions $f^0(s), f^1(s)$ can be reconstructed by solving the following system of second-order linear O$\Delta$Es:
\begin{equation}
\begin{aligned}
f^0(s+2)-f^0(s)
&=\frac{1}{x(s+1)}-x(s+2),\\[6pt]
f^1(s+2)-f^1(s)
&=\frac{1}{y(s+1)}-y(s+2).
\end{aligned}
\end{equation}
These equations follow from \eqref{eq:nonlinear_system}, \eqref{eq:x_y_f_linear_relation}, and the constraint \eqref{eq:constraint_x_y}. Moreover, they are equivalent to   \eqref{f0f1}.

\end{rem}

\medskip
\emph{(3) General $k\geq 3$.}
%
Similarly, by substituting \eqref{eq:lpkdv_difference_ISC_general_solution} into
\eqref{eq:lpkdv_difference_reduction_potential}, the functions $f^0(s),\ldots,f^{k-2}(s)$ 
satisfy the nonlinear O$\Delta$Es
\begin{equation}
\label{eq:general_k_reduction_f_system}
\begin{aligned}
 f^{j+1}(s+2)-f^j(s)
 &=
 \frac{1}{
 f^{j+1}(s+1)-f^j(s+1)
 },
 \quad
 0\leq j\leq k-3,
 \\[6pt]
 c^{(-1)^{s-k}}f^0(s+2)
 -f^{k-2}(s)+\beta(s)
 &=
 \frac{1}{
 c^{(-1)^{s+1-k}}f^0(s+1)
 -f^{k-2}(s+1)+\beta(s+1)
 }.
\end{aligned}
\end{equation}

Analogously to the discussions in Remark \ref{rem:c}, we first consider the case $c\neq 1$, from which the case $c=1$ can be recovered by taking the limit $c\to 1$. 

By introducing the following $k-1$ variables, 
\begin{equation}
\label{eq:general_k_reduction_difference_variables}
 x^j(s)= U(s,j+1)-U(s,j)=
 \left\{
 \begin{aligned}
 &f^{j+1}(s)-f^j(s),
 &&0\leq j\leq k-3,\\[6pt]
 &c^{(-1)^{s-k}}f^0(s)-f^{k-2}(s)+\beta(s),
 &&j=k-2,
 \end{aligned}
 \right.
\end{equation}
and substituting them into the system \eqref{eq:general_k_reduction_f_system}, we obtain the following discrete map 
\begin{equation}
\label{eq:general_k_reduction_difference_system}
\begin{aligned}
 x^j(s)-\frac1{x^j(s+1)}
 &=
 x^{j+1}(s+2)
 -\frac1{x^{j+1}(s+1)},
 \quad
 0\leq j\leq k-3,
 \\[6pt]
 x^{k-2}(s)-\frac1{x^{k-2}(s+1)}
 &=
 c^{(-1)^{s-k}}
 \left(
 x^0(s+2)-\frac1{x^0(s+1)}
 \right).
\end{aligned}
\end{equation}
Its Lax pair is given by
\begin{equation}
\label{eq:Lax_pair_most_general}
\mathcal L(s;\zeta)=
 c^{\frac{(-1)^{1-k}\left((-1)^s-1\right)}{2}}
  \mathcal  J(s;\zeta) \mathcal K^{k-3}(s;\zeta)  \cdots \mathcal K^0 (s;\zeta),
 \quad
 \mathcal M(s;\zeta)
 =
 \begin{pmatrix}
  -\dfrac1{x^0(s+1)}&-\zeta\\[10pt]
  1&x^0(s+1)
 \end{pmatrix},
\end{equation}
where 
\begin{equation*}
\begin{aligned}
\label{eq:lax_general_matricesAB}
  \mathcal J(s;\zeta)=
 \begin{pmatrix}
  c^{(-1)^{s-k}}(\zeta-1)-x^{k-2}(s)x^0(s+1)
  &-\zeta x^0(s+1)\\[8pt]
  x^{k-2}(s)&\zeta
 \end{pmatrix}, 
 \end{aligned}
 \end{equation*}
 and
 \begin{equation}
   \mathcal K^{j}(s;\zeta) =\begin{pmatrix}
\zeta-1-x^j(s)x^{j+1}(s+1)
  &-\zeta x^{j+1}(s+1)\\[8pt]
  x^j(s)&\zeta
   \end{pmatrix},\quad j=0,1,\ldots, k-3.
 \end{equation}
Details of the derivation are provided in Appendix \ref{app:lax_derivation}. In particular, for $k=3$, the resulting Lax pair reduces to \eqref{4dim_volume_preserving_mapping_Lax_pair}.

\begin{rem}

When $c\neq 1$, once the variables $x^j(s) \, (j=0,1,\ldots,k-2)$ are determined, the functions 
$f^0(s), f^1(s), \ldots, f^{k-2}(s)$ can be obtained by solving the invertible system \eqref{eq:general_k_reduction_difference_variables}, and we have
\begin{equation}
f^j(s)
=
\frac{\displaystyle\sum_{l=0}^{k-2}x^l(s)-\beta(s)}
{c^{(-1)^{s-k}}-1}
+
\sum_{l=0}^{j-1}x^l(s),
\quad 0\leq j\leq k-2.
\end{equation}
Here, the second sum is defined to be zero when $j=0$.

The Lax pair and the discrete maps remain valid in the limit $c\to 1$. However, the functions $f^0(s), f^1(s), \ldots, f^{k-2}(s)$ must be reconstructed using a different approach. Analogously to Remark \ref{rem:c}, setting $c=1$ in the change of variables \eqref{eq:general_k_reduction_difference_variables} yields the constraint
\begin{equation}
\label{eq:general_k_ceq1_constraint}
 \sum_{j=0}^{k-2}x^j(s)
 =
 \beta(s),
\end{equation}
and the functions $f^0(s), f^1(s), \ldots, f^{k-2}(s)$ satisfy the following linear O$\Delta$Es
\begin{equation}
\label{eq:A_system_ODeltaEs_for_f_j}
f^j(s+2)-f^j(s)
=
\frac{1}{x^j(s+1)}-x^j(s+2), \quad j=0,1,\ldots,k-2.
\end{equation}

\end{rem}

\section{Conclusion}
\label{sec:conclusions_and_future_works}

In this paper, we have developed a framework for investigating conditional symmetries of quad-graph equations. By requiring the LSC to hold on the augmented system consisting of the quad-graph equation and the ISC, we have formulated conditional symmetries in terms of a consistency condition for recursive constructions on the lattice. Under suitable assumptions, we have established that the conditional LSC is equivalent to the requirement that two distinct recursive constructions yield the same value of the dependent variable at a common lattice point. This equivalence was first established for three-point conditional symmetries and subsequently extended to the general $(2k+1)$-point case. The resulting consistency condition provides a practical method for determining conditional symmetries without directly solving the conditional LSC.


As an application, we have investigated conditional symmetries of the lpKdV equation. In the three-point case (i.e., $k=1$), we have identified several families of conditional symmetries. We have further extended the analysis to general $(2k+1)$-point conditional symmetries for arbitrary $k\geq 2$, considering several ans\"atze for their characteristics. Within these ans\"atze, we have derived several families of conditional symmetries and investigated the associated reductions. The resulting reductions include previously studied twisted reductions. For one of these families, we have derived a nonlinear integrable discrete map for each $k\geq 3$ and constructed the corresponding Lax pairs. 
When $k=3$, the resulting map reduces to the McMillan map. These results demonstrate the effectiveness of the consistency condition in identifying conditional symmetries and investigating their reductions for quad-graph equations.

The present analysis has been restricted to generalized conditional symmetries whose characteristics depend on the values of the dependent variable at specific sets of $2k+1$ lattice points. Further investigations could extend the present analysis to more general cases and provide a broader classification of generalized conditional symmetries beyond the ans\"atze considered here. It would also be interesting to investigate whether these infinitely many conditional symmetries exhibit a relationship analogous to that between classical generalized symmetries and master symmetries of integrable lattice equations. Other directions for future research include a more detailed analysis of the resulting reductions and their solutions, as well as extending the consistency condition to other quad-graph equations, including nonintegrable equations. Such investigations may provide deeper insight into the role of conditional symmetries in the reduction and analysis of fully discrete nonlinear equations.



\appendix
\section{Derivation of the Lax pair \eqref{eq:Lax_pair_most_general} for the 
integrable discrete map \eqref{eq:general_k_reduction_difference_system}}
\label{app:lax_derivation}

Throughout this appendix, we assume $k\geq 3$.
For the lpKdV equation \eqref{eq:lpkdv_equation}, its Lax pair corresponds to the linear problem 
\begin{equation}
\label{eq:original_lin_prob}
\Psi(m+1,n) =\mathcal L(m,n;\zeta) \Psi(m,n), 
\quad 
\Psi(m,n+1) = \mathcal M(m,n;\zeta) \Psi(m,n),
\end{equation}
where $\Psi$ is a wave function on the lattice, $\zeta$ is the spectral parameter, and the matrices $\mathcal L(m,n;\zeta), \mathcal M(m,n;\zeta)$ are given by \cite{HietarintaJoshiNijhoff2016}:
\begin{equation}
\mathcal L(m,n;\zeta) = 
\begin{pmatrix} 
u_{0,0} & -u_{0,0} u_{1,0} - \zeta
\\[8pt]
1 & -u_{1,0} 
\end{pmatrix}, \quad 
\mathcal M(m,n;\zeta) = 
\begin{pmatrix}
u_{0,0} & 1 - \zeta - u_{0,0} u_{0,1} 
\\[8pt]
1 & -u_{0,1}
\end{pmatrix}.
\end{equation}
The compatibility condition of the linear problem \eqref{eq:original_lin_prob} yields the Lax equation, also known as the zero-curvature condition, as follows
\begin{equation}\label{olp}
\mathcal L(m,n+1;\zeta) \mathcal  M(m,n;\zeta) = \mathcal  M(m+1,n;\zeta) \mathcal  L(m,n;\zeta),
\end{equation}
which is equivalent to the lpKdV equation.

We now transform the linear problem to the coordinates $(s,t)$ given by \eqref{eq:lpkdv_difference_reduction_coordinates}, namely, $s=m+n$, $t=m$, and $U(s,t)=u(m,n)$, and  define
\begin{equation}
 \Psi'(s,t) =\Psi(m,n)= \Psi(t,s-t),
 \end{equation}
 and 
 \begin{equation}\label{LM'}
 \begin{aligned}
 \mathcal L'(s,t;\zeta) &=\mathcal L(m,n;\zeta)=\mathcal L(t,s-t;\zeta),\\[6pt]
\mathcal  M'(s,t;\zeta) & =\mathcal M(m,n;\zeta)= \mathcal M(t,s-t;\zeta).
\end{aligned}
\end{equation}
The linear problem \eqref{eq:original_lin_prob} then becomes
\begin{equation}
\label{eq:linear_problem_change_of_coordinate}
 \Psi'(s+1,t+1)
 =\mathcal L'(s,t;\zeta)\Psi'(s,t), \quad
 \Psi'(s+1,t)
 =\mathcal M'(s,t;\zeta)\Psi'(s,t),
\end{equation}
%
and the corresponding Lax equation reads
\begin{equation}
\label{eq:zero_curv_cond_change_of_coordinate}
 \mathcal L'(s+1,t;\zeta)\mathcal M'(s,t;\zeta)=\mathcal M'(s+1,t+1;\zeta)\mathcal L'(s,t;\zeta).
\end{equation}
%
By denoting $U_{i,j}=U(s+i,t+j)$, the Lax matrices \eqref{LM'} can be written as
\begin{equation}
\begin{aligned}
 \mathcal L'(s,t;\zeta)
 &=
 \begin{pmatrix}
  U(s,t) & -U(s,t)U(s+1,t+1)-\zeta\\[8pt]
  1 & -U(s+1,t+1)
 \end{pmatrix}
 =
 \begin{pmatrix}
  U_{0,0} & -U_{0,0}U_{1,1}-\zeta\\[8pt]
  1 & -U_{1,1}
 \end{pmatrix}
 \end{aligned}
\end{equation}
 and 
 \begin{equation}
\begin{aligned}
 \mathcal M'(s,t;\zeta)
 &=
 \begin{pmatrix}
  U(s,t) & 1-\zeta-U(s,t)U(s+1,t)\\[8pt]
  1 & -U(s+1,t)
 \end{pmatrix}
 =
 \begin{pmatrix}
  U_{0,0} & 1-\zeta-U_{0,0}U_{1,0}\\[8pt]
  1 & -U_{1,0}
 \end{pmatrix}.
\end{aligned}
\end{equation}

To obtain an ideal form, we consider the \textit{gauge transformation} \cite{Bridgman2013,Tran2009} by defining a wave function $\Phi(s,t)$ and an invertible transformation matrix $\mathcal Z(s,t)$ as follows
\begin{equation}
\label{eq:gauge}
 \Phi(s,t)=\mathcal Z(s,t) \Psi'(s,t),
 \quad
 \mathcal Z(s,t)=
 \begin{pmatrix}
 1&-U(s+1,t+1)\\[8pt]
 0&1
 \end{pmatrix}.
\end{equation}
Using \eqref{eq:linear_problem_change_of_coordinate}, we have
\begin{equation*}
\begin{aligned}
\Phi(s+1,t+1)
&=\mathcal Z(s+1,t+1) \Psi'(s+1,t+1)
\\
&=\mathcal Z(s+1,t+1) \mathcal L'(s,t;\zeta)\Psi'(s,t)
\\
&=\mathcal Z(s+1,t+1) \mathcal L'(s,t;\zeta) \mathcal Z^{-1}(s,t) \Phi(s,t),
\\
\Phi(s+1,t)
&=\mathcal Z(s+1,t) \Psi'(s+1,t)
\\
&=\mathcal Z(s+1,t) \mathcal M'(s,t;\zeta)\Psi'(s,t)
\\
&=\mathcal Z(s+1,t) \mathcal M'(s,t;\zeta) \mathcal Z^{-1}(s,t) \Phi(s,t).
\end{aligned}
\end{equation*}
Therefore, by defining matrices $\mathcal A(s,t;\zeta), \mathcal B(s,t;\zeta)$ as
\begin{equation}
\label{eq:gauged-def}
 \begin{aligned}
 \mathcal A(s,t;\zeta)
 &=\mathcal Z(s+1,t+1)\mathcal L'(s,t;\zeta)\mathcal Z^{-1}(s,t),\\
 \mathcal B(s,t;\zeta)
 &=\mathcal Z(s+1,t)\mathcal M'(s,t;\zeta)\mathcal Z^{-1}(s,t),
 \end{aligned}
\end{equation}
the linear problem \eqref{eq:linear_problem_change_of_coordinate} is gauge transformed into
\begin{equation}
\label{eq:gauged-lin-diagonal}
 \begin{aligned}
 \Phi(s+1,t+1)= \mathcal A(s,t;\zeta)\Phi(s,t),\quad 
 \Phi(s+1,t)= \mathcal B(s,t;\zeta)\Phi(s,t),
 \end{aligned}
\end{equation}
and the Lax equation is
\begin{equation}
\label{eq:gauged-zc}
\mathcal A(s+1,t;\zeta) \mathcal B(s,t;\zeta)
 =
 \mathcal B(s+1,t+1;\zeta) \mathcal A(s,t;\zeta).
\end{equation}

The linear problem \eqref{eq:gauged-lin-diagonal} is not standard as
 both shifts in the $s$- and $t$-directions appear in the first relation. To transform it to the standard form, by assuming that the determinant of $\mathcal B(s,t;\zeta)$ does not vanish, namely $\zeta\neq1$, we define $\mathcal C(s,t;\zeta)=\mathcal B^{-1}(s,t+1;\zeta) \mathcal A(s,t;\zeta)$ so that 
\begin{equation}
\begin{aligned}
\Phi(s,t+1)
&= \mathcal B^{-1}(s,t+1;\zeta) \Phi(s+1,t+1)\\
&= \mathcal B^{-1}(s,t+1;\zeta) \mathcal A(s,t;\zeta)\Phi(s,t)\\
&= \mathcal C(s,t;\zeta)\Phi(s,t).
\end{aligned}
\end{equation}
Here, the gauge transformation, together with the equation
\eqref{eq:lpkdv_difference_reduction_potential},\footnote{
The Lax equation
\eqref{eq:zero_curv_cond_change_of_coordinate}
	is equivalent to the lpKdV equation \eqref{eq:lpkdv_difference_reduction_potential} written in the $(s,t)$ coordinates, i.e., 
\begin{equation}
\label{eq:lpKdV_change_of_coor}
U_{2,1}-U_{0,0}-\frac1{U_{1,1}-U_{1,0}}=0,
\end{equation}
which is applied to obtain the representations in
\eqref{eq:mathcal_AB}.} 
enables us to represent each entry of the matrices $\mathcal A(s,t;\zeta)$,
$\mathcal B(s,t;\zeta)$,  $\mathcal C(s,t;\zeta)$ in terms of total differences
of $U(s,t)$ in the $t$-direction, namely, 
\begin{equation}
\label{eq:mathcal_AB}
\mathcal A(s,t;\zeta)
 =
 \begin{pmatrix}
 -\bigl(U_{0,1}-U_{0,0}\bigr)
 -\dfrac{1}{U_{1,2}-U_{1,1}}&-\zeta\\[8pt]
 1&0
 \end{pmatrix},\quad 
 \mathcal B(s,t;\zeta)
 =
 \begin{pmatrix}
 -\dfrac{1}{U_{1,1}-U_{1,0}}&-\zeta\\[8pt]
 1&U_{1,1}-U_{1,0}
 \end{pmatrix},
\end{equation}
and
\begin{equation}
\label{eq:mathcal_C}
 \begin{aligned}
 \mathcal C(s,t;\zeta)
 &=\frac{1}{\zeta-1}
 \begin{pmatrix}
 \begin{gathered}
 \zeta-1-\bigl(U_{0,1}-U_{0,0}\bigr)
 \bigl(U_{1,2}-U_{1,1}\bigr)
 \end{gathered}
 &-\zeta\bigl(U_{1,2}-U_{1,1}\bigr)\\[8pt]
 U_{0,1}-U_{0,0}&\zeta
 \end{pmatrix}.
 \end{aligned}
\end{equation}

\begin{rem}\label{rem:abc}
In particular, for $j=0,1,\ldots,k-3$,  the transformation \eqref{eq:general_k_reduction_difference_variables} allows us to express the matrices above as follows
\begin{equation*}
\mathcal A(s,j;\zeta)
 =
 \begin{pmatrix}
 -x^j(s)
 -\dfrac{1}{x^{j+1}(s+1)}&-\zeta\\[8pt]
 1&0
 \end{pmatrix},\quad 
 \mathcal B(s,j;\zeta)
 =
 \begin{pmatrix}
 -\dfrac{1}{x^j(s+1)}&-\zeta\\[8pt]
 1&x^j(s+1)
 \end{pmatrix},
\end{equation*}
and
\begin{equation*}
 \begin{aligned}
 \mathcal C(s,j;\zeta)
 &=\frac{1}{\zeta-1}
 \begin{pmatrix}
 \begin{gathered}
 \zeta-1-x^j(s)x^{j+1}(s+1)
 \end{gathered}
 &-\zeta x^{j+1}(s+1)\\[8pt]
 x^j(s)&\zeta
 \end{pmatrix}.
 \end{aligned}
\end{equation*}

By using \eqref{eq:lpkdv_difference_reduction_twist}, we have 
   \begin{equation*}
\begin{aligned}
U(s+1,k)-U(s+1,k-1)
&=
\left\{c^{(-1)^{s+1-k}}U(s+1,1)+\beta(s+1)\right\}-
\left\{c^{(-1)^{s+1-k}}U(s+1,0)+\beta(s+1)\right\}\\
&=
c^{(-1)^{s+1-k}}x^0(s+1).
\end{aligned}
\end{equation*}
Then for $t=k-2$, we can obtain
\begin{equation*}
\mathcal A(s,k-2;\zeta)
 =
 \begin{pmatrix}
 -x^{k-2}(s)
 -\dfrac{1}{c^{(-1)^{s+1-k}} x^0(s+1)}&-\zeta\\[8pt]
 1&0
 \end{pmatrix},\quad 
 \mathcal B(s,k-2;\zeta)
 =
 \begin{pmatrix}
 -\dfrac{1}{x^{k-2}(s+1)}&-\zeta\\[8pt]
 1& x^{k-2}(s+1)
 \end{pmatrix},
\end{equation*}
and
\begin{equation*}
 \begin{aligned}
 \mathcal C(s,k-2;\zeta)
 &=\frac{1}{\zeta-1}
\begin{pmatrix}
  \zeta-1-c^{(-1)^{s+1-k}}x^{k-2}(s)x^0(s+1)
  &-\zeta c^{(-1)^{s+1-k}}x^0(s+1)\\[8pt]
  x^{k-2}(s)&\zeta
 \end{pmatrix}.
 \end{aligned}
\end{equation*}
Similarly, we can get 
\begin{equation*}
 \mathcal B(s,k-1;\zeta)
=
\begin{pmatrix}
-\dfrac{c^{(-1)^{s-k}}}{x^0(s+1)}&-\zeta\\[10pt]
1&c^{(-1)^{s+1-k}}x^0(s+1)
\end{pmatrix},
\end{equation*}
which will be needed later.
\end{rem}




To summarize, by the change of coordinates from $(m,n)$ to $(s,t)$ and the gauge transformation, the original linear problem \eqref{eq:original_lin_prob} becomes
\begin{equation}
\label{eq:gauged-lin}
 \begin{aligned}
 \Phi(s+1,t)= \mathcal B(s,t;\zeta)\Phi(s,t), \quad  \Phi(s,t+1)= \mathcal C(s,t;\zeta)\Phi(s,t),
 \end{aligned}
\end{equation}
and the Lax equation becomes 
\begin{equation}
\label{eq:local-C-B}
    \mathcal B(s,t+1;\zeta) \mathcal C(s,t;\zeta)=\mathcal C(s+1,t;\zeta) \mathcal B(s,t;\zeta).
\end{equation}
Now \eqref{eq:gauged-lin} is in the form of a standard linear problem, and the Lax equation \eqref{eq:local-C-B} can be derived directly from the compatibility condition of \eqref{eq:gauged-lin} under the $(s,t)$-coordinates.

We now impose the reduction \eqref{eq:lpkdv_difference_reduction_twist} on the linear problem \eqref{eq:gauged-lin} to obtain the Lax pairs for the reduced systems. 
By defining the \textit{monodromy matrix} (see, e.g., \cite{papageorgiou1990integrable}) 
\begin{equation}
\mathcal P(s;\zeta)=\mathcal C(s,k-2;\zeta)\cdots \mathcal C(s,1;\zeta) \mathcal C(s,0;\zeta),
\end{equation}
we have the following relation for the wave function $\Phi$:
\begin{equation}
\Phi(s,k-1)=\mathcal P(s;\zeta)\Phi(s,0).
\end{equation}
By applying the Lax equation \eqref{eq:local-C-B} recursively, we have
\begin{equation*}
\begin{aligned}
\mathcal P(s+1;\zeta)\mathcal B(s,0;\zeta)
&=
\mathcal C(s+1,k-2;\zeta)\cdots \mathcal C(s+1,1;\zeta)
\underbrace{\mathcal C(s+1,0;\zeta) \mathcal B(s,0;\zeta)}_{=\mathcal B(s,1;\zeta) \mathcal C(s,0;\zeta)}
\\
&=
\mathcal C(s+1,k-2;\zeta)\cdots \mathcal C(s+1,2;\zeta)
\underbrace{\mathcal C(s+1,1;\zeta) \mathcal B(s,1;\zeta)}_{=\mathcal B(s,2;\zeta) \mathcal C(s,1;\zeta)}
\mathcal C(s,0;\zeta)
\\
&\ \ \vdots
\\
&=
\underbrace{\mathcal C(s+1,k-2;\zeta) \mathcal B(s,k-2;\zeta)}_{=\mathcal B(s,k-1;\zeta) \mathcal C(s,k-2;\zeta)}
\mathcal C(s,k-3;\zeta)\cdots \mathcal C(s,1;\zeta) \mathcal C(s,0;\zeta)
\\
&=
\mathcal B(s,k-1;\zeta)
\mathcal C(s,k-2;\zeta) \mathcal C(s,k-3;\zeta)\cdots \mathcal C(s,1;\zeta) \mathcal C(s,0;\zeta)
\\
&=
\mathcal B(s,k-1;\zeta)\mathcal P(s;\zeta),
\end{aligned}
\end{equation*}
namely,
\begin{equation}
\label{eq:zero_curv_P_and_B}
\mathcal P(s+1;\zeta)\mathcal B(s,0;\zeta)=\mathcal B(s,k-1;\zeta)\mathcal P(s;\zeta).
\end{equation}

Finally, we derive the relation between the matrices $\mathcal B(s,0;\zeta)$and $\mathcal B(s,k-1;\zeta)$ using \eqref{eq:lpkdv_difference_reduction_twist} and apply this relation to \eqref{eq:zero_curv_P_and_B}, obtaining the Lax pair and the Lax equation for the system \eqref{eq:general_k_reduction_difference_system}.
%
By defining
\begin{equation}
\mathcal  R(s)
 =
 c^{\frac{(-1)^{1-k}\left(1-(-1)^s\right)}{2}}
 \begin{pmatrix}
  c^{(-1)^{s+1-k}} & 0 \\[4pt]
  0 & 1
 \end{pmatrix},
\end{equation}
we get
\begin{equation}
\label{eq:relation_B_and S}
 \mathcal B(s,k-1;\zeta)\mathcal R(s)
=
\mathcal R(s+1) \mathcal B(s,0;\zeta),
\end{equation}
where the $\mathcal B$ matrices are given in Remark \ref{rem:abc}.
By eliminating $\mathcal B(s,k-1;\zeta)$ from \eqref{eq:relation_B_and S}  with the aid of \eqref{eq:zero_curv_P_and_B},  we obtain
\begin{equation}
\mathcal R^{-1}(s+1) \mathcal P(s+1;\zeta) \mathcal B(s,0;\zeta)
=
 \mathcal B(s,0;\zeta)\mathcal R^{-1}(s)\mathcal P(s;\zeta).
\end{equation}
Finally, by defining $\mathcal L(s;\zeta), \mathcal M(s;\zeta)$ as\footnote{%
The factor $(\zeta-1)^{k-1}$ is incorporated into the definition of $\mathcal L(s;\zeta)$ to remove the singularity at $\zeta=1$, thereby ensuring that the Lax pair is well-defined at $\zeta = 1$ as well.
}
\begin{equation}
\begin{aligned}
\label{eq:def_of_L_zetaminusone}
\mathcal  L(s;\zeta)
=(\zeta-1)^{k-1} \mathcal R^{-1}(s)\mathcal P(s;\zeta), \quad
 \mathcal M(s;\zeta)
= \mathcal B(s,0;\zeta)=\begin{pmatrix}
  -\dfrac1{x^0(s+1)}&-\zeta\\[8pt]
  1&x^0(s+1)
 \end{pmatrix},
\end{aligned}
\end{equation}
we obtain the Lax equation representation of the system \eqref{eq:general_k_reduction_difference_system} as
\begin{equation}
\mathcal L(s+1;\zeta) \mathcal M(s;\zeta) = \mathcal M(s;\zeta) \mathcal L(s;\zeta).
\end{equation}
The Lax matrices \eqref{eq:def_of_L_zetaminusone} are exactly those given in \eqref{eq:Lax_pair_most_general} with 
\begin{equation}
    \mathcal J(s;\zeta) = (\zeta-1)  \begin{pmatrix}
  c^{(-1)^{s-k}} & 0 \\[4pt]
  0 & 1
 \end{pmatrix}\mathcal C(s,k-2;\zeta)
\end{equation}
and
\begin{equation}
\mathcal K^j(s;\zeta) = (\zeta-1) \mathcal C(s,j;\zeta),\quad j=0,1,\ldots, k-3.
\end{equation}

\section*{Acknowledgments}
LP was partially supported by JSPS
KAKENHI (JP24K06852), and JST CREST (JPMJCR24Q5). 

\bibliographystyle{abbrv}
\bibliography{main}

\end{document}